\documentclass[sigconf, nonacm]{acmart}

\usepackage{algorithm}
\usepackage[noend]{algorithmic}
\usepackage{multirow}
\usepackage{xspace}
\usepackage{enumitem}

\newtheorem{myDef}{Definition}
\newtheorem{myThm}{Theorem}
\newtheorem{myLma}{Lemma}
\newtheorem{myEmp}{Example}
\newtheorem{myPst}{Proposition}
\newtheorem{myProblem}{Problem}

\newcommand{\spara}[1]{\smallskip\noindent{\bf #1}}
\newcommand{\stitle}[1]{\smallskip\noindent{\bf #1}}

\newcommand{\kw}[1]{\textsf{#1}\xspace}
\newcommand{\eat}[1]{}

\newcommand{\NP}{\ensuremath{\mathbf{NP}}\xspace}
\newcommand{\Poly}{\ensuremath{\mathbf{P}}\xspace}

\DeclareMathOperator*{\argmax}{arg\,max}

\begin{document}

\title[CohesER: Cohesive Aggregation for Efficient Entity Resolution]{C{\scshape ohes}ER: Cohesive Aggregation for Efficient Entity Resolution}

\author{Haitong Tang}
\affiliation[obeypunctuation=true]{%
  \institution{Zhejiang University}, \city{Hangzhou}, \country{China}%
}
\email{tht@zju.edu.cn}

\author{Haoyu Wang}
\affiliation[obeypunctuation=true]{%
  \institution{Zhejiang University}, \city{Hangzhou}, \country{China}%
}
\email{22651333@zju.edu.cn}

\author{Jiajie Fu}
\affiliation[obeypunctuation=true]{%
  \institution{Zhejiang University}, \city{Hangzhou}, \country{China}%
}
\email{jiajiefu@zju.edu.cn}

\author{Xiangyu Ke}
\affiliation[obeypunctuation=true]{%
  \institution{Zhejiang University}, \city{Hangzhou}, \country{China}%
}
\email{xiangyu.ke@zju.edu.cn}

\begin{abstract}
Entity resolution (ER) identifies and clusters database records that refer to the same real-world object despite different names, formats, or missing fields. Comparing every pair of records is too slow on large tables, so standard ER pipelines first group roughly similar records into candidate blocks (\emph{blocking}) and then run a matcher inside each block to verify true duplicates (\emph{matching}). Because candidate pairs grow quadratically with block size, calling pretrained or large language models (PLMs or LLMs) during matching dominates both runtime and API cost. Existing methods cut the cost per check through prompt batching or transitive inference, yet they still pass every blocked record to the matcher. Modern blockers already map each record to a semantic vector. Inside each block, pairwise vector similarities build a weighted \emph{block-graph} where duplicate records of one entity form dense subgraphs with weak links to other entities. {\sf CohesER} (\underline{Cohes}ive aggregation for efficient \underline{E}ntity \underline{R}esolution) adds a general \emph{Pre-Matching} layer between blocking and matching. Before any model call, it contracts each clear duplicate subgraph into one medoid \emph{super-record} of fixed length, removing internal pair checks and merging parallel boundary links at zero token cost. Because downstream matchers never split a super-record, any false merge is permanent. We therefore introduce the $\alpha$-Core-Clique ({\sf ACC}) to bridge fast $k$-cores and strict cliques, paired with a scalable Top-Down Decomposition that contracts only cliques above an adaptive similarity floor computed per block. {\sf CohesER} then resolves the contracted quotient graph with an LLM through a Question Selection Strategy ({\sf QSS}) that greedily batches connected undecided pairs. Across nine benchmarks, Pre-Matching accelerates four PLM and LLM matchers by $4.9\times$--$6.6\times$. End to end, {\sf CohesER} achieves the highest mean clustering accuracy across all nine datasets and the lowest API cost on every benchmark, cutting fees by $1.6\times$--$16.1\times$ and runtime by $2.8\times$--$24.4\times$ over leading in-context clustering methods.
\end{abstract}

\maketitle
\pagestyle{plain}

\section{Introduction}
\label{sec:intro}

Real-world databases often store multiple records for the same object, such as product listings \texttt{"Apple MacBook Air M2 16GB"} and \texttt{"MacB.\ Air (Apple M2)"} with different abbreviations, missing fields, or typos. \emph{Entity resolution} (ER) groups all records describing the same entity within one dirty table or across multiple sources~\cite{christophides2020overview,fu2025incontextclusteringbasedentityresolution}, supporting patient linkage~\cite{duncan2015building}, enterprise data management~\cite{getoor2012entity}, e-commerce catalogs~\cite{vandic2020scalable}, and official statistics~\cite{binette2022almost}.

\begin{figure}[t]
    \centering
    \includegraphics[width=0.95\columnwidth]{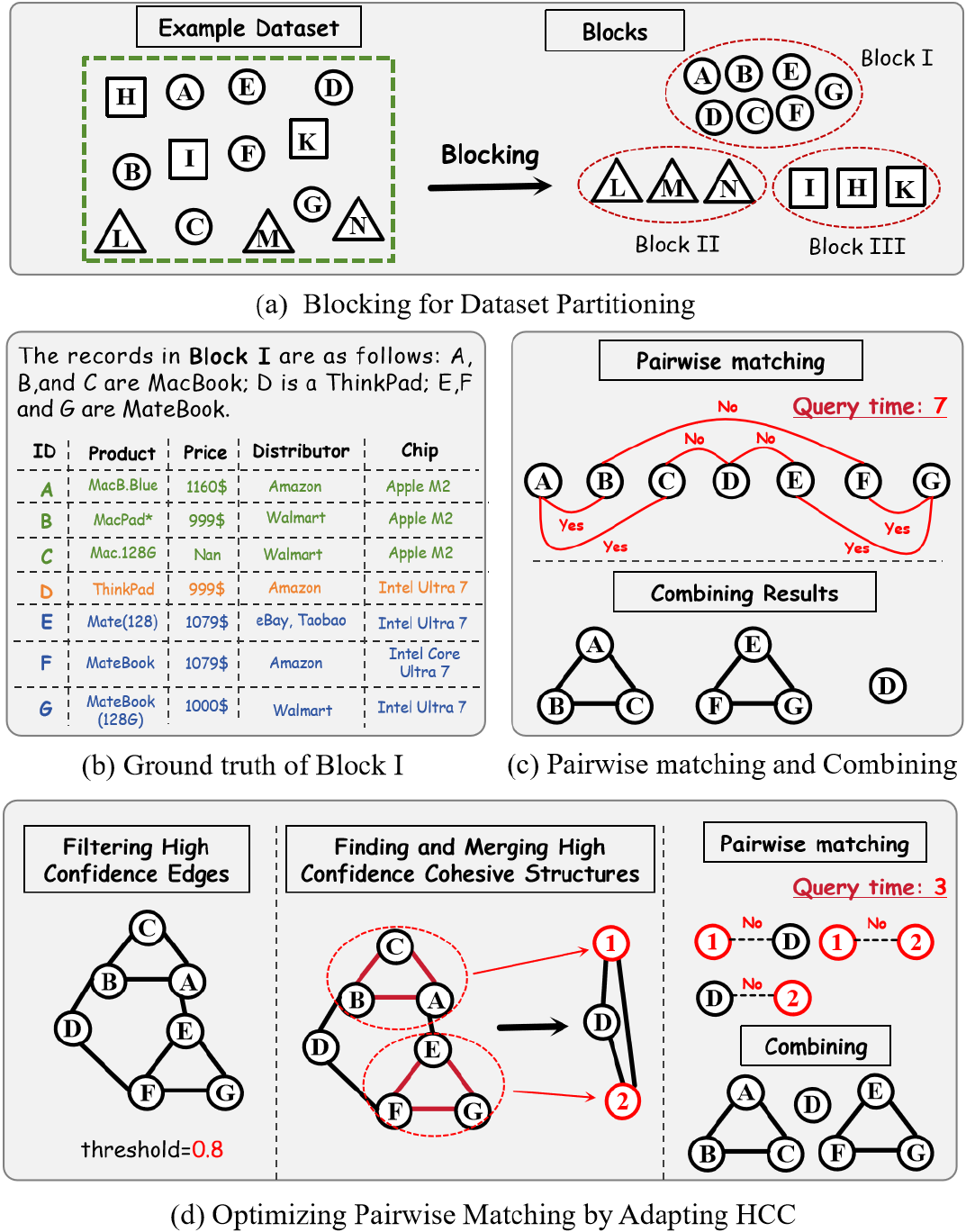}
    \caption{An ER workflow on a sample dataset. (a)~Blocking partitions records into candidate blocks. (b)~True entities in Block~I. (c)~Pairwise matching and combining over all seven records. (d)~Matching after Pre-Matching contracts dense subgraphs into super-records.}
    \label{fig:intro example}
\end{figure}

Comparing all record pairs in an $N$-row table takes $\binom{N}{2} = \Theta(N^2)$ checks, which does not scale to large datasets. Standard ER pipelines therefore run in three stages (Figure~\ref{fig:intro example}). First, \emph{blocking} uses fast indexing or hashing to group roughly similar records into smaller \emph{blocks} and drop unrelated pairs~\cite{papadakis2020blocking}. Second, \emph{matching} compares records inside each block to decide whether they describe the same object~\cite{mudgal2018deep}. Third, \emph{combining} merges pairwise decisions into disjoint clusters~\cite{christophides2020overview} (folded into matching in \S\ref{sec:ER}).

In modern ER systems, matching dominates both runtime and API cost~\cite{fan2024cost}. Accurate matchers score pairs with fine-tuned pretrained language models (PLMs)~\cite{Li_2020} or prompt large language models (LLMs) to classify pairs or cluster small batches in context~\cite{peeters2024entitymatchingllm,fu2025incontextclusteringbasedentityresolution}, paying GPU time or API fees on every call. Because a block of $|B|$ records spans up to $\binom{|B|}{2}$ pairs and real blocks hold hundreds to thousands of records, matching takes minutes to hours per dataset (\S\ref{sec:exp_generality}) even after filtering~\cite{papadakis2020blocking,galhotra2021efficient}.

Recent work lowers cost \emph{inside the matcher} by packing pair questions into one prompt~\cite{fan2024cost}, picking informative pairs~\cite{li2024booster}, or clustering subsets in context~\cite{fu2025incontextclusteringbasedentityresolution} (\S\ref{sec:related works}). Yet these methods still pass \emph{every} blocked record to the model. We instead compress each block \emph{before} matching so clear duplicates merge upfront, accelerating any downstream PLM or LLM matcher (\S\ref{sec:exp_generality}).

Where does this free compression signal come from? Vector blockers such as {\sf DeepER}~\cite{10.14778/3236187.3236198} already map each record to a semantic \emph{embedding} placing similar tuples close together, yet standard pipelines discard those vectors after bucketing~\cite{christophides2020overview,papadakis2020blocking}. Inside each block, cosine similarities among cached vectors build a weighted \emph{block-graph} in milliseconds, with records as nodes and similarities in $[0,1]$ as edge weights. Duplicates of one entity form a tight subgraph with strong internal edges and weak links to surrounding nodes~\cite{draisbach2019transforming,wang2016efficient}. Earlier graph ER methods extract cliques or relaxed cliques above one fixed global threshold~\cite{draisbach2019transforming,wang2016efficient}, ignoring external links and risking false merges in dense blocks.

{\sf CohesER} (\underline{Cohes}ive aggregation for efficient \underline{E}ntity \underline{R}esolution) models ER inside each block as progressive graph contraction by adding a \textbf{Pre-Matching} layer between blocking and matching. This layer extracts clear duplicate subgraphs from each block-graph in seconds per dataset (\S\ref{sec:exp_structure}). It contracts each group into one \emph{super-record} that stores its member IDs, centroid vector, and single medoid tuple (\S\ref{sec:pre_matching}). Because the medoid tuple has the same text length as a single record, contraction removes all internal pair checks and merges parallel boundary edges into single links at zero token cost. Pre-Matching also plays a distinct role from blocking and matching. Blocking only splits a table into smaller buckets and never merges records. Shrinking buckets further scatters true duplicates across blocks where the matcher can never compare them~\cite{papadakis2020blocking}. Pre-Matching instead merges clear duplicates inside each block without model calls whenever the block-graph structure is decisive, while leaving uncertain records connected in the quotient graph for the matcher.

\begin{myEmp}
Figure~\ref{fig:intro example}(a) splits a dataset into three blocks, with Block~I's seven laptop records ($A$--$G$, from three products) in Figure~\ref{fig:intro example}(b). In Figure~\ref{fig:intro example}(c), even with transitivity ($A{=}B$ and $B{=}C$ imply $A{=}C$) and negative transitivity ($A{=}B$ and $B{\neq}D$ imply $A{\neq}D$), resolving Block~I still takes seven model queries: four within entities and three across entities. In Figure~\ref{fig:intro example}(d), Pre-Matching prunes weak block-graph edges, revealing two tight triangles $\{A,B,C\}$ and $\{E,F,G\}$ weakly linked to $D$. Contracting them into super-records $1$ and $2$ saves all four internal queries and leaves three nodes ($1$, $D$, and $2$), resolved in three queries before expanding $1$ and $2$ back.
\end{myEmp}

While Figure~\ref{fig:intro example}(d) is simple on clean triangles, Pre-Matching on noisy blocks faces a sharp risk asymmetry: contraction is \emph{irreversible}, because downstream matchers treat each super-record as one unit and never split it. Leaving two duplicates separate is safe because the matcher can still merge them later. Contracting two distinct entities, such as 128\,GB and 256\,GB editions of one tablet, creates a permanent error. Chains across multiple hops ($A$ similar to $B$ and $B$ to $C$, but $A$ unlike $C$) must also be left to the matcher. Safe contraction therefore needs two properties at once: an \emph{inward} property requiring strong similarity among members of the group, and an \emph{outward} property requiring weak links from the group to the rest of the block. We formalize this target as a \textbf{High-Confidence Cohesive Structure (HCC)}, defined as a connected subset whose internal density is at least $\rho$ times its boundary density ($\rho>1$). Exact HCC decomposition is NP-complete (\S\ref{subsec:nphard-hcc}), and standard dense subgraph models check only the inward part. Cliques ensure all pairwise links but are NP-hard~\cite{karp1972reducibility}. Meanwhile, $k$-cores run in linear time~\cite{seidman1983network,khaouid2015k} yet allow chains across distinct entities, and $k$-trusses~\cite{wang2012truss}, $k$-plexes~\cite{balasundaram2011clique}, and $n$-clans~\cite{mokken1979cliques} are either NP-hard or impure (\S\ref{sub:evalutions}).

To bridge fast cores and strict cliques, we propose the \textbf{$\alpha$-Core-Clique ({\sf ACC})}, defined by minimum internal degree $k$ and internal density floor $\alpha$. Because irreversible contraction forbids chaining, {\sf CohesER} uses the strict clique case ($k=|S|-1$) via a fast \textbf{Top-Down Decomposition}. It uses global core numbers to seed dense regions first and admits a common neighbor only if its \emph{weakest} link into the group meets an adaptive floor $\tau_{\mathrm{abs}}$ computed per block. Every edge inside a contracted group thus clears $\tau_{\mathrm{abs}}$, securing the inward half of an HCC, while a fast boundary condition checks the outward half after extraction (\S\ref{sub:acc-hcc-link}).

Contraction also changes downstream matching. The contracted quotient graph mixes super-records of different sizes with singletons. One LLM decision on a super-record of $10$ records settles $10\times$ more underlying record pairs while using the same prompt tokens as one singleton. Slicing records in a fixed list order ignores these group sizes and wastes prompt budget on unrelated pairs. {\sf CohesER} instead tracks an \emph{unresolved graph} whose edges mark pairs not yet judged as matches or non-matches, and uses a \textbf{Question Selection Strategy ({\sf QSS})} to greedily grow connected LLM batches. Each batch merges shared undecided neighbors when records match and settles large groups of non-matches in one call.

\spara{Contributions.}
We make four contributions:
\begin{itemize}[leftmargin=3.5mm, itemsep=2pt, topsep=3pt]
    \item \textbf{General Pre-Matching:} A graph contraction layer between blocking and matching that merges clear duplicate subgraphs into super-records with zero model calls.
    \item \textbf{{\sf ACC} model and decomposition:} An NP-completeness proof for exact HCC decomposition, the {\sf ACC} model with an HCC boundary check, and a fast Top-Down Decomposition with adaptive block thresholds.
    \item \textbf{Graph {\sf QSS} batching:} A greedy batch selector on the unresolved graph weighted by super-record sizes and shared undecided neighbors.
    \item \textbf{Evaluation:} On nine benchmarks, Pre-Matching speeds up four matchers by $4.9\times$--$6.6\times$, and {\sf CohesER} achieves top mean \textsc{Acc} at $1.6\times$--$16.1\times$ lower cost and $2.8\times$--$24.4\times$ faster time than leading clustering methods (\S\ref{sec:exp}).
\end{itemize}

\section{Related Work}
\label{sec:related works}

We review prior work along two lines: entity resolution matchers and dense subgraph decompositions.

\spara{Entity Resolution Methods.}
ER methods~\cite{christophides2020overview,papadakis2020blocking,barlaug2021neural,binette2022almost} evolved from manual rules to neural and LLM matchers. Early rule systems test similarity predicates or matching dependencies~\cite{singh2017synthesizing,duncan2015building}, while {\sf Magellan}~\cite{konda2016magellan} trains classifiers on engineered features with active learning~\cite{qian2017active}. Crowdsourced systems~\cite{das2017falcon,wang2012crowdercrowdsourcingentityresolution,chai2016cost,vesdapunt2014crowdsourcing,10.14778/2536336.2536337} send hard pairs to workers and order questions by partial orders or expected gain. Deep matchers learn text representations: {\sf DeepER}~\cite{10.14778/3236187.3236198} and {\sf DeepMatcher}~\cite{mudgal2018deep} use recurrent and attention networks, and {\sf Ditto}~\cite{Li_2020} fine-tunes Transformers on serialized pairs, followed by token alignment~\cite{fu2020hiermatcher,yao2022hiergat}, unsupervised matching across tables~\cite{zeng2024multiem}, spatial context~\cite{balsebre2022geoer}, and collective inference~\cite{deng2022deepcollective}.

Recent LLM matchers support accurate zero-shot and few-shot ER without labeled training data~\cite{narayan2022fmwrangle,peeters2024entitymatchingllm}. Because prompting an LLM for every candidate pair is expensive, current systems follow two main designs. \emph{Pairwise} methods classify record pairs: {\sf ComEM}~\cite{wang2025match} ranks candidates locally before top-$k$ LLM checks, {\sf BatchER} ({\sf BQ})~\cite{fan2024cost} packs multiple pair questions into one API call, and {\sf BoostER}~\cite{li2024booster} selects pairs that best refine possible partitions. By contrast, \emph{in-context clustering} methods ({\sf LLM-CER}~\cite{fu2025incontextclusteringbasedentityresolution}, {\sf ClusterLLM}~\cite{zhang2023clusterllm}) group small record subsets per prompt, and {\sf BrewER}~\cite{zecchini2023brewer} resolves entities on demand. However, all of these methods operate \emph{inside} matching and still send every blocked record to the LLM. {\sf CohesER} instead contracts clear duplicate subgraphs \emph{before} matching so fewer nodes and edges reach the model, and runs {\sf QSS} only on remaining boundary edges.

\spara{Cohesive Subgraphs and Graph Decompositions.}
Graph mining defines dense subgraph models trading strictness for speed. A clique~\cite{hastad1996clique} links every vertex pair, $k$-plexes~\cite{seidman1978graph,balasundaram2011clique} allow up to $k-1$ missing internal edges per vertex, and $n$-cliques or $n$-clans~\cite{mokken1979cliques} bound shortest path distance by $n$, though finding maximum subgraphs under any of them is NP-hard. In linear time, $k$-core peeling~\cite{seidman1983network,khaouid2015k} strips vertices of degree below $k$ in $O(|V|+|E|)$ steps, and $k$-truss~\cite{wang2012truss} retains edges in at least $k-2$ triangles. These models target global social or web graphs, whereas in ER Pre-Matching any false merge permanently fuses distinct entities. Prior ER graph methods include {\sf pBlocking}~\cite{galhotra2021efficient}, which refines blocks from match feedback, and {\sf MCC}~\cite{draisbach2019transforming} and $\delta$-clique~\cite{wang2016efficient}, which extract cliques or relaxed cliques above one fixed threshold without checking external links. {\sf CohesER} pairs fast core ordering with an adaptive floor in each block and a checkable HCC boundary condition.

\section{Preliminaries}
\label{sec:preliminaries}

\subsection{Entity Resolution}
\label{sec:ER}

Entity resolution can be formulated either as pairwise record linkage across tables or as entity clustering~\cite{christophides2020overview}. Following prior clustering ER work~\cite{saeedi2017comparative,fu2025incontextclusteringbasedentityresolution}, we study \emph{entity clustering}, where each record refers to one real-world object and the goal is to partition the dataset into disjoint clusters, one per distinct entity. Under this formulation, matching is transitive: if record $r_1$ matches $r_2$ and $r_2$ matches $r_3$, then all three records belong to the same cluster and describe the same entity.

\begin{myDef}[Entity Resolution]
\label{def:er}
Given a set of records $\mathcal{R}=\{r_1,\dots,r_N\}$, where each record $r_i$ is a tuple of attributes and values, entity resolution outputs a partition $\mathbb{P}=\{\mathcal{P}_1,\dots,\mathcal{P}_m\}$ of $\mathcal{R}$ with $\mathcal{P}_i\neq\emptyset$, $\mathcal{P}_i\cap\mathcal{P}_j=\emptyset$ for $i\neq j$, and $\bigcup_{i=1}^m \mathcal{P}_i=\mathcal{R}$, so that each cluster $\mathcal{P}_i$ holds all records referring to one distinct real-world entity. Two records match ($r_i \equiv r_j$) iff they belong to the same cluster, and do not match ($r_i \not\equiv r_j$) otherwise.
\end{myDef}

A standard ER pipeline runs \emph{blocking} followed by \emph{matching}~\cite{christophides2020overview,papadakis2020blocking,galhotra2021efficient}. Blocking assigns similar records to candidate blocks $\mathbb{B}=\{B_1,\dots,B_M\}$ (disjoint LSH buckets in \S\ref{sec:blocking}), cutting candidate pair checks from $\binom{N}{2}=O(N^2)$ to $\sum_{i=1}^M \binom{|B_i|}{2}=O(\sum_{i=1}^M |B_i|^2)$. Matching then resolves candidate pairs inside each block to form the partition $\mathbb{P}$~\cite{mudgal2018deep,Li_2020,fu2020hiermatcher}. Our Pre-Matching layer sits between blocking and matching to compress each block $B_i$ into fewer candidate nodes using the block-graph model defined next.

\subsection{Block-Graph Cohesion}
\label{sec:structural-density}

\spara{Block-graph notation.}
To preserve high recall, blocking places records of several nearby entities into one bucket. When a vector blocker encodes records as embeddings, each block defines a simple undirected weighted \emph{block-graph} $G=(V,E,W)$. Each vertex $v\in V$ represents a blocked record, each unordered edge $(u,v)\in E$ ($u\neq v$) links a pair whose cosine similarity meets a liberal cutoff $\beta\in(0,1]$ (\S\ref{sec:blocking}), and $W:E\!\to\![\beta,1]$ assigns weight $w(u,v)$. For $S\subseteq V$, let $E(S)=\{(u,v)\in E\mid u,v\in S\}$ be the internal edges with total weight $W(S)=\sum_{e\in E(S)} w(e)$. For disjoint $S,Y\subseteq V$, let $E(S,Y)=\{(u,v)\in E\mid u\in S,v\in Y\}$ be the edges between $S$ and $Y$ with total weight $W(S,Y)=\sum_{e\in E(S,Y)} w(e)$.

\begin{myDef}[Structural Density]
\label{def:struct-density}
For a subset $S\subseteq V$ with $|S|\ge 2$, the \emph{internal density} is the average similarity over all $\binom{|S|}{2}$ vertex pairs in $S$:
\begin{equation}
\label{eq:def-delta}
\delta(S)=\frac{2\,W(S)}{|S|\,(|S|-1)}.
\end{equation}
For disjoint non-empty subsets $S,Y\subseteq V$, the \emph{boundary density} is the average similarity over all $|S|\cdot|Y|$ pairs between $S$ and $Y$:
\begin{equation}
\label{eq:outer-density}
\delta(S,Y)=\frac{W(S,Y)}{|S|\,|Y|},
\end{equation}
with $\delta(S,\emptyset)=0$ by convention when $Y=\emptyset$.
\end{myDef}

Counting missing or pruned pairs as weight $0$, $\delta(S)$ equals $\frac{|E(S)|}{\binom{|S|}{2}}\cdot\frac{W(S)}{|E(S)|}$ when $E(S)\neq\emptyset$, which is the product of edge density and mean edge similarity. Thus $\delta(S)$ penalizes missing internal edges and low similarity weights at the same time ($\delta(S)=1$ iff $S$ is a clique with edge weights of $1$, and $\delta(S,V\!\setminus\!S)=0$ iff $E(S,V\!\setminus\!S)=\emptyset$). Duplicate records of one entity share high mutual similarity and link weakly to other entities in the block, giving high $\delta(S)$ and low $\delta(S,V\!\setminus\!S)$. We call this contrast between strong internal density and weak external density \emph{cohesion}, as it marks a group that is both compact inside and separated from surrounding records. For example, suppose three duplicate laptop records have mutual edge weights of $0.90$ and only two surviving $0.72$ edges to four outside records. Their internal density is $\delta(S)=0.90$, whereas their boundary density over all $3\times 4=12$ cross pairs is $\delta(S,V\!\setminus\!S)=1.44/12=0.12$, which is $7.5\times$ lower than $\delta(S)$.

\begin{myDef}[High-Confidence Cohesive Structure]
\label{def:hcc}
Given a separation ratio $\rho>1$, a connected subset $C\subseteq V$ with $|C|\ge 2$ is a \emph{High-Confidence Cohesive Structure} (HCC) if
\begin{equation}
\label{eq:hcc-condition}
\delta(C)\;\ge\;\rho\cdot\delta(C,\,V\!\setminus\!C).
\end{equation}
\end{myDef}

The ratio $\rho$ sets how much stronger internal similarity must be than boundary similarity: for instance, $\rho=2$ accepts $C$ only when its internal density is at least twice its boundary density, so larger $\rho$ yields fewer but purer groups. When $C=V$, $\delta(V,\emptyset)=0$ and Eq.~\eqref{eq:hcc-condition} holds trivially. Two points guide how we use Definition~\ref{def:hcc} in practice. First, Eq.~\eqref{eq:hcc-condition} is purely \emph{relative}: without a similarity floor, a weak pair could pass Eq.~\eqref{eq:hcc-condition} simply because a large $|V\!\setminus\!C|$ pushes $\delta(C,V\!\setminus\!C)$ near zero. Second, graph cohesion is a structural proxy rather than a proof of identity. Instead of testing Eq.~\eqref{eq:hcc-condition} alone, our {\sf ACC} decomposition (\S\ref{solution}) enforces an \emph{absolute} minimum edge floor $\tau_{\mathrm{abs}}$ in each block, and Proposition~\ref{prop:acc-implies-hcc} gives an $O(|E(S,V\!\setminus\!S)|)$ boundary condition certifying when an {\sf ACC} satisfies Eq.~\eqref{eq:hcc-condition}. Section~\ref{sec:exp_structure} evaluates super-record purity across all nine benchmarks.

\section{Problem Formulation}
\label{sub:problem}

Building Pre-Matching around HCCs raises three basic questions: (1)~when block contraction saves substantial matching cost (\S\ref{sub:necessity}), (2)~whether classical dense subgraph models capture Definition~\ref{def:hcc} well on real ER block-graphs (\S\ref{sub:evalutions}), and (3)~whether exact HCC decomposition can be solved in polynomial time (\S\ref{subsec:nphard-hcc}). Section~\ref{sec:problem for hcc} turns these findings into two formal design problems.

\subsection{Necessity of Pre-Matching}
\label{sub:necessity}

Traditional ER pipelines pass each block $B_i$ to the matcher as a flat set of records~\cite{christophides2020overview,papadakis2020blocking,konda2016magellan}, ignoring block-graph structure at high runtime and token cost.
First, duplicate records of one entity form a dense subgraph $H_j$ in $G_i$, modeled as an HCC in Definition~\ref{def:hcc}.
Second, running a matcher on flat $B_i$ rebuilds each $H_j$ from scratch. It spends up to $\binom{|H_j|}{2}$ pairwise model calls or at least $|H_j|-1$ transitive calls (plus $\Omega(|H_j|)$ tuples in prompt tokens), along with repeated checks from outside records to every member of $H_j$.
Contracting each clear subgraph $H_j$ into one super-record of fixed length beforehand (\S\ref{solution}) deletes all $\binom{|H_j|}{2}$ internal edges and merges parallel boundary links into single quotient edges with zero model calls (\S\ref{sec:pre_matching}). Because contraction happens before model inference, its savings grow with duplicate count across PLM and LLM matchers alike ($4.9\times$--$6.6\times$ in \S\ref{sec:exp_generality}), as long as super-records remain pure. This raises the question of which graph model best isolates pure entities.

\subsection{Choice of Cohesive Structure}
\label{sub:evalutions}

\begin{table}[t]
\centering
\caption{Comparison of five classical dense structures tuned on validation data. Best F1, \textsc{Acc}, Coverage, and Time split across different models and thresholds.}
\label{tab:hcc_comparison}
\scriptsize
\setlength{\tabcolsep}{3.5pt}
\begin{tabular*}{\columnwidth}{@{\extracolsep{\fill}}llcccc@{}}
\toprule
\textbf{Dataset} & \textbf{Structure} & \textbf{F1} & \textbf{\textsc{Acc}} & \textbf{Coverage} & \textbf{Time (s)} \\
\midrule
\multirow{5}{*}{\emph{AS}}
 & $k$-core   & 0.8887 & \textbf{0.9191} & 0.1226 & \textbf{0.02} \\
 & $k$-truss  & 0.6311 & 0.5934 & 0.2462 & 0.06 \\
 & clique     & \textbf{0.8891} & 0.9091 & 0.5257 & 0.04 \\
 & $n$-clan   & 0.7226 & 0.8312 & \textbf{0.6997} & 0.09 \\
 & $k$-plex   & 0.6865 & 0.8890 & 0.6258 & 0.03 \\
\midrule
\multirow{5}{*}{\emph{Citeseer}}
 & $k$-core   & \textbf{0.9970} & 0.9940 & 0.1356 & \textbf{0.22} \\
 & $k$-truss  & 0.3227 & 0.1927 & 0.3313 & 0.25 \\
 & clique     & 0.9927 & \textbf{0.9983} & 0.7417 & 0.34 \\
 & $n$-clan   & 0.9919 & 0.9964 & \textbf{0.7504} & 0.46 \\
 & $k$-plex   & 0.9920 & 0.9978 & 0.7493 & 0.38 \\
\midrule
\multirow{5}{*}{\emph{Cora}}
 & $k$-core   & 0.8894 & 0.8575 & 0.3286 & \textbf{0.05} \\
 & $k$-truss  & 0.8141 & 0.8564 & 0.4774 & 0.11 \\
 & clique     & \textbf{0.8957} & \textbf{0.9013} & 0.8980 & 0.08 \\
 & $n$-clan   & 0.8009 & 0.8785 & \textbf{0.9431} & 0.18 \\
 & $k$-plex   & 0.7896 & 0.8979 & 0.9172 & 0.07 \\
\bottomrule
\end{tabular*}
\end{table}

\spara{Candidate structures and protocol.}
To see whether classical decompositions satisfy Definition~\ref{def:hcc}, we check two competing goals: \emph{clustering purity}, preventing permanent false merges, and \emph{Coverage} (fraction of records placed in super-records), driving cost savings. We evaluate five standard models from loose to strict ($k$-core~\cite{seidman1983network,khaouid2015k}, $k$-truss~\cite{wang2012truss}, $n$-clan~\cite{mokken1979cliques}, $k$-plex~\cite{seidman1978graph,balasundaram2011clique}, and clique~\cite{hastad1996clique,draisbach2019transforming}) on settlement benchmark \emph{AS}~\cite{saeedi2017comparative}, \emph{Citeseer}, and \emph{Cora}. Sweeping each model's parameter on a validation split, Table~\ref{tab:hcc_comparison} reports the best F1 setting alongside \textsc{Acc}, Coverage, and time (\S\ref{sec:exp_structure} extends this to all nine datasets).

\spara{Findings.}
Table~\ref{tab:hcc_comparison} reveals a clear split among purity, Coverage, and speed across classical models. Fast $k$-core peeling runs in $0.02$--$0.22$\,s and reaches top \textsc{Acc} on \emph{AS} ($0.9191$) and F1 on \emph{Citeseer} ($0.9970$) only at large $k$, which shrinks Coverage to $0.12$--$0.33$. Clique with a fixed threshold wins F1 on \emph{AS} and \emph{Cora}, yet lags behind $n$-clan in Coverage by $17.4$ points on \emph{AS} ($0.5257$ vs.\ $0.6997$) and drops sharply on sparser blocks (\S\ref{sec:exp_structure}). By contrast, $n$-clan and $k$-plex raise Coverage but lose precision ($0.69$--$0.72$ F1 on \emph{AS}), while $k$-truss trails on both metrics. No single classical model achieves high purity, high Coverage, and fast runtime at once, motivating the $\alpha$-Core-Clique ({\sf ACC}) in \S\ref{sub:alpha_core_clique}.

\subsection{Hardness of HCC Decomposition}
\label{subsec:nphard-hcc}

Because standard models miss this balance, a natural alternative is to partition each block-graph directly into exact HCCs (Definition~\ref{def:hcc}). Even deciding whether a block-graph splits into disjoint HCCs of size at least $3$, however, is NP-complete.

\begin{myProblem}[{\scshape HCC Decomposition}]
\label{def-hcc-decomp}
Given a block-graph $G=(V,E,W)$ with $|V|=3q$ (under pruning cutoff $\beta\in(0,1]$) and a fixed separation ratio $\rho>1$, decide whether $V$ partitions into $q$ disjoint subsets $\{C_1,\dots,C_q\}$ covering $V$ such that every $C_i$ satisfies Definition~\ref{def:hcc} and $|C_i|\ge 3$.
\end{myProblem}

Without a target count $q$ (or size bound), the single set $\{V\}$ always satisfies $\delta(V,\emptyset)=0$. In plain ER terms, a positive instance of Problem~\ref{def-hcc-decomp} is an ideal block that Pre-Matching could resolve on its own by splitting $V$ into $q$ clean entity groups with no uncertain records left over. Because even this clean split is NP-hard, exact HCC recovery on general noisy blocks is intractable too.

\begin{myThm}
\label{thm:hcc-nphard}
\textsc{HCC Decomposition} (Problem~\ref{def-hcc-decomp}) is NP-complete for every fixed $\rho>1$.
\end{myThm}

\begin{proof}
Membership in \NP follows because connectivity and Eq.~\eqref{eq:hcc-condition} can be checked for $q$ subsets in $O(|V|^2)$ time. For hardness, we reduce from \textsc{Partition Into Triangles} on graphs $G_0=(V_0,E_0)$ with $|V_0|=3q_0$ and maximum degree $\Delta(G_0)\le 4$, which is NP-complete~\cite{garey1979computers,vanrooij2013partition}. Fix a rational $\varepsilon$ satisfying
\begin{equation}
\label{eq:eps-window}
\frac{2}{3\rho-1} \;<\; \varepsilon \;<\; \frac{1}{\rho}.
\end{equation}
This interval is non-empty because $\rho>1$. Set $t=\max(0,\lceil\frac{2}{3(1/\rho-\varepsilon)}\rceil+1-q_0)$ and add $t$ disjoint isolated triangles to $G_0$ to form $G'_0=(V,E'_0)$ on $n=3q$ vertices ($q=q_0+t$) with $\Delta(G'_0)\le 4$ and $n > 3 + \frac{2}{1/\rho-\varepsilon}$. Clearly $G_0$ splits into $q_0$ triangles iff $G'_0$ splits into $q$ triangles. Build the complete weighted block-graph $G=(V,E,W)$ (with $\beta\le\varepsilon$) by setting $w(u,v)=1$ for $(u,v)\in E'_0$ and $w(u,v)=\varepsilon$ for $(u,v)\notin E'_0$.

Since $|V|=3q$ and $|C_i|\ge 3$, every $q$-partition of $V$ consists only of $3$-vertex sets. For any $3$-set $C\subseteq V$ with $m\in\{0,1,2,3\}$ internal $E'_0$-edges and $s$ cut $E'_0$-edges into $V\setminus C$, we have $\delta(C)=(m+(3-m)\varepsilon)/3$ and
\begin{equation}
\label{eq:boundary-window}
\begin{split}
\varepsilon \;\le\; \delta(C,V\setminus C)
&\;=\; \varepsilon + \frac{s(1-\varepsilon)}{3(n-3)}\\
&\;\le\; \varepsilon + \frac{s}{3(n-3)}.
\end{split}
\end{equation}
(\emph{Forward.}) If $G'_0$ splits into $q$ triangles $\{C_1,\dots,C_q\}$, each $C_i$ has $m=3$ ($\delta(C_i)=1$) and at most $4-2=2$ external $E'_0$-edges per vertex ($s\le 6$). Eq.~\eqref{eq:boundary-window} then gives $\rho\,\delta(C_i,V\setminus C_i)\le \rho\varepsilon + \frac{2\rho}{n-3} < 1 = \delta(C_i)$ by our choice of $n$.
(\emph{Reverse.}) Conversely, if $G$ admits $q$ disjoint HCCs $\{C_1,\dots,C_q\}$ and some $3$-set $C_i$ has $m\le 2$, Eq.~\eqref{eq:eps-window} implies $(2+\varepsilon)/3 < \rho\varepsilon$, so $\delta(C_i)\le(2+\varepsilon)/3 < \rho\varepsilon \le \rho\,\delta(C_i,V\setminus C_i)$, violating Definition~\ref{def:hcc}. Every $C_i$ is thus a triangle of $G'_0$.
\end{proof}

\spara{Remark.}
Both parts of the reduction, weak edges of weight $\varepsilon>0$ and bounded group size, are needed. Setting non-edges to $0$ lets disconnected components satisfy $\delta(C,V\setminus C)=0$ even when sparse inside, while unbounded $|C_i|$ shrinks the density gap $1-1/\binom{|C_i|}{2}$ toward zero. Theorem~\ref{thm:hcc-nphard} rules out exact HCC recovery in polynomial time unless $\Poly=\NP$.

\subsection{Problem Statements}
\label{sec:problem for hcc}

Given Theorem~\ref{thm:hcc-nphard}, Pre-Matching needs a tractable graph model paired with a fast extraction algorithm:

\begin{myProblem}[{\scshape Computable HCC Realization}]
\label{def-problem1}
Design a subgraph family $\mathcal{F}$ over $G=(V,E,W)$ such that (i)~membership $S\in\mathcal{F}$ can be decided in polynomial time, and (ii)~a fast boundary check certifies when $S\in\mathcal{F}$ satisfies Definition~\ref{def:hcc} for $\rho>1$.
\end{myProblem}

\begin{myProblem}[{\scshape Scalable Structure Discovery}]
\label{def-problem2}
Given $G=(V,E,W)$ and $\mathcal{F}$ from Problem~\ref{def-problem1}, extract disjoint instances of $\mathcal{F}$ with high vertex coverage in time nearly linear in $|V|+|E|$, leaving remaining vertices as singletons for the matcher.
\end{myProblem}

Problem~\ref{def-problem2} does not force every vertex into a group. Leaving uncertain boundary records as singletons avoids permanent false merges while keeping Pre-Matching far cheaper than matching.

\section{Solution: General Pre-Matching via {\sf ACC} Decomposition}
\label{solution}

We solve Problems~\ref{def-problem1}--\ref{def-problem2} in three parts. First, \S\ref{sub:alpha_core_clique} defines the $\alpha$-Core-Clique ({\sf ACC}) family from $k$-cores to cliques. Next, \S\ref{solution_acc} presents a fast Top-Down Decomposition algorithm that extracts strict {\sf ACC} cliques. Finally, \S\ref{sub:acc-hcc-link} proves a direct boundary check linking {\sf ACC} back to Definition~\ref{def:hcc}.

\subsection{The $\alpha$-Core-Clique Structure}
\label{sub:alpha_core_clique}

\spara{Notation.}
Let $G=(V,E,W)$ be an ER block-graph whose vertices represent records and whose edge weights $w(u,v)\in[\beta,1]$ meet the cutoff $\beta\in(0,1]$ (\S\ref{sec:blocking}). The \emph{global core number} $c(v)$ of $v\in V$ is the largest $k$ such that $v$ belongs to the $k$-core of $G$~\cite{seidman1983network,khaouid2015k}, computed once in $O(|V|+|E|)$ time by reverse peeling. For $v\in V$ and $S\subseteq V$, let $N(v)=\{u\in V\mid (u,v)\in E\}$ be $v$'s neighbors in $G$, $\deg_S(v)=|N(v)\cap S|$ its degree inside $G[S]$, and $N_{\mathrm{out}}(S)=(\bigcup_{u\in S}N(u))\setminus S$ the outside neighbors of $S$.

\spara{Core and density spectrum.}
Minimum internal degree bounds weighted density $\delta(S)$ from below:

\begin{myLma}
\label{lma:spectrum}
Let $S\subseteq V$ with $|S|\ge 2$ satisfy $\deg_S(v)\ge k$ for every $v\in S$. Then
\begin{equation}
\label{eq:alpha-min}
\delta(S)\;\ge\;\frac{\beta\,k}{|S|-1}\;=:\;\alpha_{\min}(k,|S|).
\end{equation}
\end{myLma}
\begin{proof}
Summing $\deg_S(v)\ge k$ over $v\in S$ gives $2|E(S)|=\sum_{v\in S}\deg_S(v)\ge k|S|$. Because every edge satisfies $w(e)\ge\beta$, we have $W(S)\ge\beta|E(S)|$. Plugging both bounds into $\delta(S)=2W(S)/(|S|(|S|-1))$ yields
\begin{equation}
\label{eq:spectrum-proof}
\delta(S)\;\ge\;\frac{2\beta\,|E(S)|}{|S|(|S|-1)}\;\ge\;\frac{\beta k|S|}{|S|(|S|-1)}\;=\;\frac{\beta k}{|S|-1}.
\end{equation}
\end{proof}

Because $k\le |S|-1$ in any simple graph, $\alpha_{\min}(k,|S|)\in(0,\beta]$ grows with $k$ from the $k$-core case ($\alpha=\alpha_{\min}(k,|S|)$) up to $\beta$ at $k=|S|-1$, where $G[S]$ is a weighted clique.

\begin{myDef}[$\alpha$-Core-Clique]
\label{def:alpha-core-clique}
Given $k\in\mathbb{N}^+$ and $\alpha\in(0,1]$, a subset $S\subseteq V$ with $|S|\ge 2$ is an \emph{$\alpha$-Core-Clique}, written $\mathrm{ACC}(k,\alpha)$, if it satisfies
\begin{align}
\label{eq:acc-c1}
\text{\rm(C1)}\;\;& G[S]\;\text{is connected},\\
\label{eq:acc-c2}
\text{\rm(C2)}\;\;& \min_{v\in S}\deg_S(v)\,\ge\,k,\\
\label{eq:acc-c3}
\text{\rm(C3)}\;\;& \delta(S)\,\ge\,\alpha.
\end{align}
\end{myDef}

Definition~\ref{def:alpha-core-clique} pairs degree $k$ (minimum internal neighbors) with density $\alpha$ (minimum average internal similarity), solving Problem~\ref{def-problem1}(i) in $O(|S|+|E(S)|)$ time: (C1) by BFS, (C2) by counting degrees, and (C3) by summing $W(S)$. Setting $\alpha\le\alpha_{\min}(k,|S|)$ makes (C3) redundant with (C2). Choosing $k<|S|-1$ with $\alpha>\alpha_{\min}(k,|S|)$ gives subgraphs denser than a plain $k$-core while allowing missing internal edges. Setting $k=|S|-1$ requires a weighted clique of density at least $\max(\alpha,\beta)$.

\spara{Why use the clique case for Pre-Matching.}
The general $\mathrm{ACC}(k,\alpha)$ family separates graph modeling from task risk. Because super-records are never split later, allowing missing edges ($k<|S|-1$) risks chaining across multiple hops: a bridge record between two distinct entities $u$ and $w$ can pass degree and density checks without an edge $(u,w)$, fusing both entities permanently. Algorithm~\ref{alg:acc} therefore uses the strict clique setting $k=|S|-1$ with an adaptive floor $\alpha=\tau_{\mathrm{abs}}$ in each block. This blocks chaining while using core numbers $c(v)\ge\tau_c$ to filter and rank seeds quickly.

\begin{myEmp}[{\sf ACC} example]
\label{ex:acc-instantiation}
At $\beta=0.7$, a $5$-vertex subgraph $G[S]$ with minimum degree $3$ satisfies $\delta(S)\ge\alpha_{\min}(3,5)=0.7\cdot 3/4=0.525$ by Lemma~\ref{lma:spectrum}. If $S$ has density $0.80$, it is an $\mathrm{ACC}(3,0.80)$, stricter than a plain $3$-core without needing all $10$ edges of a $5$-clique. For irreversible Pre-Matching, setting $k=4$ ($\mathrm{ACC}(4,\tau_{\mathrm{abs}})$) also ensures that every internal pair is directly linked.
\end{myEmp}

\subsection{Top-Down $\alpha$-Core-Clique Decomposition}
\label{solution_acc}

Because finding maximum cliques is NP-hard, Algorithm~\ref{alg:acc} extracts disjoint $\mathrm{ACC}(|S|-1,\tau_{\mathrm{abs}})$ subgraphs greedily top-down. One $O(|V|+|E|)$ reverse-peeling pass computes core numbers $c(v)$, after which expansion starts from dense seeds inside $G[H]$ induced by $H=\{v\in V\mid c(v)\ge\tau_c\}$ with edge set $E_H=E(H)$.

\spara{Design choices.}
Three properties of ER block-graphs guide Algorithm~\ref{alg:acc} and set it apart from clique heuristics with a fixed threshold:
(i)~\emph{Seeding by core number:} Every clique $K\subseteq V$ of size $|K|\ge\tau_c+1$ has internal degree $|K|-1\ge\tau_c$ and is guaranteed to stay inside $H=\{v\in V\mid c(v)\ge\tau_c\}$. By contrast, an isolated pair ($c(v)=1$) has only one unsupported similarity score and is safer left to the matcher. Filtering to $c(v)\ge\tau_c=3$ keeps all cliques of size at least $4$ (plus dense cliques of size $2$--$3$ inside $H$), and sorting $H$ by $(c(v),\sum_{u\in N(v)}w(u,v))$ descending (ties broken by vertex ID) starts each cluster at its densest core.
(ii)~\emph{Adaptive threshold per block:} Similarity scores shift across blocks, domains, and encoders. One global cutoff either splits entities in sparser blocks or merges distinct entities in dense blocks. Estimating $\tau_{\mathrm{abs}}$ in each block from order statistics adapts to local similarity scales automatically.
(iii)~\emph{Admission by weakest link:} Noisy boundary records, such as a paper sharing a co-author with two authors of the same name, often have one strong link and several weak links into an entity group. Scoring candidates by their \emph{minimum} edge weight into $S$ stops strong edges from hiding weak links across entities.

\spara{Adaptive threshold per block.}
Surviving edges in a block come from two bands: strong edges between duplicates of the same entity and weaker edges between similar records of different entities that passed $\beta$. Let $\Omega$ be $G$'s edge weights, uniformly sampled down to $|\Omega|\le s_0=4{,}096$ when $|E|>s_0$ in $O(\min(|E|,s_0)\log s_0)=O(|E|)$ time ($\tau_{\mathrm{abs}}=\beta$ if $\Omega=\emptyset$). Using the median $\mathrm{med}(\Omega)$ and scaled MAD $\sigma_b=1.4826\cdot\mathrm{MAD}(\Omega)$, which tolerates up to $50\%$ outlier edges between distinct entities, we set
\begin{equation}
\label{eq:sampled-floor}
\tau_{\mathrm{abs}}\;=\;\max\!\bigl(\,\mathrm{med}(\Omega)-k_{\mathrm{abs}}\,\sigma_b,\;\beta\,\bigr),
\end{equation}
where $k_{\mathrm{abs}}$ (default $0.75$, in $\sigma_b$ units) places $\tau_{\mathrm{abs}}$ just below typical weights within an entity and above weaker links across entities, keeping Eq.~\eqref{eq:sampled-floor} invariant to linear shifts in similarity while ensuring $\tau_{\mathrm{abs}}\ge\beta$. In skewed blocks where edges between distinct entities outnumber edges within entities, $\mathrm{med}(\Omega)$ can fall into the lower band. Sorting $\Omega$ as $w_{(1)}\le\dots\le w_{(|\Omega|)}$ with gaps $g_j=w_{(j+1)}-w_{(j)}$, we check indices $j$ with $w_{(j)}\ge\mathrm{med}(\Omega)$ and $|\Omega|-j\ge\binom{\tau_c}{2}$. If the largest gap $g_{j^\ast}$ exceeds $\max(\sigma_b,\delta_{\min})$ ($\delta_{\min}=0.05$), we set $\tau_{\mathrm{abs}}\leftarrow w_{(j^\ast+1)}$ to retain only the upper band of weights without triggering on isolated tail edges.

\spara{Admission by weakest link.}
A candidate $v\notin S$ can join $S$ iff $\deg_S(v)=|S|$, keeping $S$ a clique. We score each candidate by its weakest edge into $S$,
\begin{equation}
\label{eq:min-linkage}
\ell(v;S)\;=\;\min_{u\in S,\,(u,v)\in E} w(u,v),
\end{equation}
and repeatedly add
\begin{equation}
\label{eq:argmax-rule}
v^\ast=\argmax_{v:\,\deg_S(v)=|S|}\ \ell(v;S),
\end{equation}
stopping once $\ell(v^\ast;S)<\tau_{\mathrm{abs}}$ or no candidate remains. With $W(v;S)=\sum_{u\in S,(u,v)\in E}w(u,v)$, scoring instead by average density gain (for $|S|\ge 2$),
\begin{equation}
\label{eq:avg-gain}
\delta(S\cup\{v\})-\delta(S)\;=\;\frac{2\bigl((|S|-1)W(v;S)-2W(S)\bigr)}{|S|(|S|-1)(|S|+1)},
\end{equation}
is positive iff $W(v;S)/|S| > \delta(S)$. That rule checks only $v$'s \emph{mean} weight into $S$, letting strong edges hide a weak link near $\beta$. Requiring $\ell(v^\ast;S)\ge\tau_{\mathrm{abs}}$ instead ensures $w(e)\ge\tau_{\mathrm{abs}}$ for all $e\in E(S)$ and thus $\delta(S)\ge\tau_{\mathrm{abs}}$, satisfying (C3) directly.

\begin{algorithm}[t]
\small
\caption{Top-Down $\alpha$-Core-Clique Decomposition}
\label{alg:acc}
\begin{flushleft}
{\bf Input:} Block-graph $G=(V,E,W)$ ($w\ge\beta$); core filter $\tau_c$; offset $k_{\mathrm{abs}}$.\\
{\bf Output:} Disjoint $\alpha$-Core-Clique collection $\mathcal{H}$.
\end{flushleft}
\begin{algorithmic}[1]
    \STATE $\mathcal{H}\leftarrow\emptyset$;\; $\textsc{occupied}\leftarrow\emptyset$
    \STATE $\tau_{\mathrm{abs}}\leftarrow\textsc{AdaptiveThreshold}(\Omega,k_{\mathrm{abs}},\beta)$ \hfill \COMMENT{Eq.~\eqref{eq:sampled-floor}}
    \STATE Compute $c(v)$ for all $v\in V$ via reverse peeling \hfill \COMMENT{P1}
    \STATE $H\leftarrow\{v\in V\mid c(v)\ge\tau_c\}$;\; $N_H(v)\leftarrow N(v)\cap H$
    \STATE Sort $H$ by $\bigl(c(v),\,\sum_{u\in N(v)}w(u,v)\bigr)$ descending \hfill \COMMENT{P2}
    \FOR{$s_i\in H$ in sorted order}
        \IF{$s_i\in\textsc{occupied}$} \STATE \textbf{continue} \ENDIF
        \STATE $S\leftarrow\{s_i\}$;\; $\omega\leftarrow\emptyset$;\; $\mathrm{cnt}\leftarrow\emptyset$ \hfill \COMMENT{P3 init}
        \FOR{$v\in N_H(s_i)$ with $v\notin\textsc{occupied}$}
            \STATE $\omega(v)\leftarrow w(s_i,v)$;\; $\mathrm{cnt}(v)\leftarrow 1$
        \ENDFOR
        \STATE Build max heap $\mathcal{Q}$ over $\mathrm{dom}(\omega)$ keyed by $\omega$
        \WHILE{$\mathcal{Q}\neq\emptyset$}
            \STATE $v^\ast\leftarrow\mathcal{Q}.\textsc{pop}()$ \hfill \COMMENT{max $\omega(v^\ast)$}
            \IF{$\mathrm{cnt}(v^\ast)<|S|$} \STATE \textbf{continue} \label{line:clique-test} \hfill \COMMENT{non-clique} \ENDIF
            \IF{$\omega(v^\ast)<\tau_{\mathrm{abs}}$} \STATE \textbf{break} \label{line:invariant} \ENDIF
            \STATE $S\leftarrow S\cup\{v^\ast\}$ \label{line:admit}
            \FOR{$u\in N_H(v^\ast)$ with $u\in\mathcal{Q}$}
                \STATE $\mathrm{cnt}(u)\leftarrow\mathrm{cnt}(u)+1$;\; $\omega(u)\leftarrow\min\bigl(\omega(u),w(v^\ast,u)\bigr)$
                \STATE Decrease-key of $u$ in $\mathcal{Q}$
            \ENDFOR
        \ENDWHILE
        \IF{$|S|\ge 2$}
            \STATE $\mathcal{H}\leftarrow\mathcal{H}\cup\{S\}$;\; $\textsc{occupied}\leftarrow\textsc{occupied}\cup S$
        \ENDIF
    \ENDFOR
    \STATE \textbf{return} $\mathcal{H}$
\end{algorithmic}
\end{algorithm}

\spara{Data structures, correctness, and complexity.}
In P3, a hash set stores $S$ ($O(1)$ lookup), hash maps track $\omega(v)=\ell(v;S)$ and $\mathrm{cnt}(v)=\deg_S(v)$ per seed, and a binary max heap $\mathcal{Q}$ over $\mathrm{dom}(\omega)\subseteq H$ supports \textsc{pop} and \textsc{decrease-key} in $O(\log|\mathcal{Q}|)=O(\log|H|)$ time. Candidates not linked to an added $v^\ast$ keep $\mathrm{cnt}(u)<|S|$ and are skipped on pop (line~\ref{line:clique-test}). Every output $S$ ($|S|\ge 2$) has $\deg_S(v)=|S|-1$ (line~\ref{line:clique-test}) and $w(e)\ge\tau_{\mathrm{abs}}$ (line~\ref{line:invariant}), forming a valid $\mathrm{ACC}(|S|-1,\tau_{\mathrm{abs}})$. Note that $\tau_c$ and $k$ play distinct roles: $\tau_c$ filters global core numbers $c(v)$ in $G$ to select dense seeds in P2, whereas the internal degree certified by Definition~\ref{def:alpha-core-clique} is $k=|S|-1$. Since $\omega(u)$ only decreases via $\min(\omega(u),w(v^\ast,u))$, stopping at the first $\omega(v^\ast)<\tau_{\mathrm{abs}}$ is exact.

For runtime, P1 computes core numbers and weighted degrees in $O(|V|+|E|)$ time~\cite{khaouid2015k}, while P2 builds $N_H(\cdot)$ in $O(|V|+|E|)$ and sorts $H$ in $O(|H|\log|H|)$. In P3, each $s_i\in H$ is seeded at most once, pushing and popping at most $\deg_H(s_i)$ neighbors ($\le\sum_{s_i\in H}\deg_H(s_i)=2|E_H|$ pops total). Every vertex $v^\ast$ added at line~\ref{line:admit} gives $|S|\ge 2$ and enters \textsc{occupied} permanently, running the key update loop at most once ($\le\sum_{v^\ast\in H}\deg_H(v^\ast)=2|E_H|$ updates):
\begin{equation}
\label{eq:complexity}
T_{\textsc{acc}}\;=\;O\bigl(|V|+|E|+(|H|+|E_H|)\log|H|\bigr),
\end{equation}
in $O(|V|+|E|)$ space. On an $n$-record block with $m_b$ edges and mean degree $\bar d_H$ in $G[H]$, this takes $O(n+m_b+n\bar d_H\log n)$ time, far below $\Theta(n^2)$ pairwise matching.

\spara{Example and default settings.}
Consider a block of five records ($\beta=0.7$, $\tau_c=3$) with one entity $\{v_1,v_2,v_3,v_4\}$ of six internal weights $\{0.89,0.90,0.91,0.92,0.93,0.94\}$ (highest weighted degree at $v_1$) and a fifth record $v_5$ linked to $v_1,\dots,v_4$ with weights $\{0.84,0.82,0.78,0.76\}$. Every vertex has $c(v)=4\ge\tau_c$. Over all $10$ edges, $\mathrm{med}(\Omega)=0.895$, $\mathrm{MAD}(\Omega)=0.040$, $\sigma_b=0.059$, and Eq.~\eqref{eq:sampled-floor} at $k_{\mathrm{abs}}=0.75$ gives $\tau_{\mathrm{abs}}\approx 0.851$. Seeding at $v_1$ adds $v_2,v_3,v_4$ (all links $\ge 0.89$) and rejects $v_5$ ($\ell(v_5;\{v_1,\dots,v_4\})=0.76<0.851$), recovering $\{v_1,v_2,v_3,v_4\}$ cleanly and leaving $v_5$ as a singleton so the downstream matcher can judge it from full record text. A mean density cutoff at $0.85$ would instead merge all five records permanently ($\delta=0.869$). Because $k_{\mathrm{abs}}$ is measured in local $\sigma_b$ units, we fix $\tau_c=3$ and $k_{\mathrm{abs}}=0.75$ across all nine datasets without retuning (\S\ref{sec:exp_structure}).

\subsection{From $\alpha$-Core-Clique back to HCC}
\label{sub:acc-hcc-link}

Algorithm~\ref{alg:acc} solves Problem~\ref{def-problem2} and enforces internal density (C3) ($\delta(S)\ge\alpha$). To finish Problem~\ref{def-problem1}(ii), we prove an observable boundary check showing when an {\sf ACC} satisfies Definition~\ref{def:hcc}.

\begin{myPst}[{\sf ACC}$\Rightarrow$HCC Certificate]
\label{prop:acc-implies-hcc}
Let $G=(V,E,W)$ have edge weights in $[\beta,1]$, and let $S\subsetneq V$ ($|S|\ge 2$) be an $\mathrm{ACC}(k,\alpha)$ (for $S=V$, Definition~\ref{def:hcc} holds trivially). Let $w_{\max}^{\mathrm{out}}(S)$ be the maximum weight over cut edges $E(S,V\setminus S)$ ($0$ if $N_{\mathrm{out}}(S)=\emptyset$). If
\begin{equation}
\label{eq:acc-to-hcc}
\alpha\;\ge\;\rho\cdot w_{\max}^{\mathrm{out}}(S)\cdot\frac{|N_{\mathrm{out}}(S)|}{|V\setminus S|},
\end{equation}
then $S$ is an HCC of $G$ under Definition~\ref{def:hcc} with separation ratio $\rho$.
\end{myPst}

\begin{proof}
Because $V\setminus S\neq\emptyset$ and each $u\in S$ sends at most $|N_{\mathrm{out}}(S)|$ edges into $V\setminus S$ of weight at most $w_{\max}^{\mathrm{out}}(S)\le 1$, we have $W(S,V\setminus S)\le w_{\max}^{\mathrm{out}}(S)\cdot|S|\cdot|N_{\mathrm{out}}(S)|$. Dividing by $|S|\,|V\setminus S|$ and chaining with (C3) ($\delta(S)\ge\alpha$) and Eq.~\eqref{eq:acc-to-hcc} yields
\begin{equation}
\label{eq:bridge-chain}
\begin{split}
\delta(S)\;\ge\;\alpha\;&\ge\;\rho\cdot w_{\max}^{\mathrm{out}}(S)\cdot\frac{|N_{\mathrm{out}}(S)|}{|V\setminus S|}\\
&\ge\;\rho\cdot\delta(S,V\setminus S).
\end{split}
\end{equation}
Connectivity (C1) and $|S|\ge 2$ complete Definition~\ref{def:hcc}.
\end{proof}

Condition~\eqref{eq:acc-to-hcc} turns the abstract ratio $\rho$ of Definition~\ref{def:hcc} into observable quantities computed in $O(|E(S,V\setminus S)|)$ time from $\alpha=\tau_{\mathrm{abs}}$, $w_{\max}^{\mathrm{out}}(S)$, and $|N_{\mathrm{out}}(S)|/|V\setminus S|$. It can filter $\mathcal{H}$ when strict $\rho$ separation is required, while our default pipeline uses $\tau_{\mathrm{abs}}$ directly (\S\ref{sec:exp_structure}).

\begin{figure*}[t]
\centering
\includegraphics[width=0.84\textwidth]{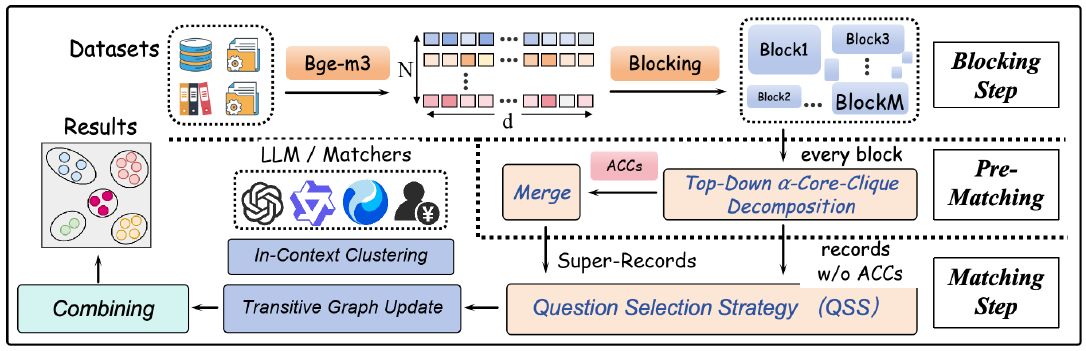}
\caption{Overview of the proposed {\sf CohesER} entity resolution pipeline.}
\label{fig:overview}
\end{figure*}

\section{End-to-End ER Solution Pipeline}
\label{new pipline}

Figure~\ref{fig:overview} shows how {\sf CohesER} integrates \S\ref{solution}'s decomposition into three stages. First, \textbf{Blocking} (\S\ref{sec:blocking}) encodes records as dense vectors and hashes them with LSH into candidate blocks. Second, \textbf{Pre-Matching} (\S\ref{sec:pre_matching}) builds a pruned block-graph on each block, runs Algorithm~\ref{alg:acc}, and contracts extracted {\sf ACC} cliques into super-records. Third, \textbf{Matching} (\S\ref{matching}) resolves remaining uncertain links via {\sf QSS} and in-context LLM clustering.

\subsection{Blocking Step}
\label{sec:blocking}

Keyword blocking misses duplicates written with different words, while comparing all vector pairs brings back the $O(N^2)$ cost that blocking avoids. To preserve high recall in nearly linear time, {\sf CohesER} combines dense vectors with locality sensitive hashing (LSH). Each tuple $r_v=\{(a_t,\text{val}_t)\}_{t=1}^T\in\mathcal{R}$ is serialized ($\texttt{a\_1: val\_1; \dots}$) and encoded by \kw{Bge-m3}~\cite{chen2024bgem3} into a unit vector $\mathbf{e}_v\in\mathbb{R}^d$ ($d=1024$, though any dense encoder works unchanged). Random hyperplane LSH~\cite{gionis1999similarity} hashes vectors into disjoint buckets $\mathbb{B}=\{B_1,\dots,B_M\}$, splitting any bucket with $|B_i|>B_{\max}$ using extra hash bits. This bounds candidate pairs to $O(\sum_{i=1}^M |B_i|^2)\le O(N B_{\max})$ and block-graph memory to $O(B_{\max}^2)$. Both $\mathbb{B}$ and the cached vector matrix $\mathbf{E}\in\mathbb{R}^{N\times d}$ pass to Pre-Matching, and all baselines in \S\ref{sec:exp} share the exact same blocks $\mathbb{B}$.

\subsection{General Pre-Matching Module}
\label{sec:pre_matching}

Given a block $B_i\in\mathbb{B}$ and its cached vectors, Pre-Matching builds a compressed candidate set $B'_i$ in two steps (center panel of Figure~\ref{fig:overview}).

\spara{Block-graph construction.}
We build $G_i=(V_i,E_i,W_i)$ on $V_i=B_i$ and retain edges $(u,v)$ whose cosine similarity $w(u,v)=\langle\mathbf{e}_u,\mathbf{e}_v\rangle$ meets the cutoff $\beta\in(0,1]$. A loose $\beta$ preserves recall for true duplicates, while the adaptive floor $\tau_{\mathrm{abs}}\ge\beta$ in Eq.~\eqref{eq:sampled-floor} leaves cluster purity insensitive to the exact choice of $\beta$ (\S\ref{sec:exp_structure}).

\spara{Contraction and dual super-record representation.}
Running Algorithm~\ref{alg:acc} on $G_i$ extracts disjoint cliques $\mathcal{H}_i=\{H_1,H_2,\dots\}$ satisfying $\mathrm{ACC}(|H_j|-1,\tau_{\mathrm{abs}})$. Each $H_j\in\mathcal{H}_i$ is contracted into one super-record $S_j$ storing $\mathrm{clone}(S_j)=H_j$ and the unit centroid vector (non-zero because $\langle\mathbf{e}_u,\mathbf{e}_v\rangle\ge\beta>0$ gives $\|\sum_{v\in H_j}\mathbf{e}_v\|_2>\sqrt{|H_j|}$)
\begin{equation}
\label{eq:centroid}
\mathbf{e}_{S_j}\;=\;\frac{\sum_{v\in H_j}\mathbf{e}_v}{\bigl\|\sum_{v\in H_j}\mathbf{e}_v\bigr\|_2}.
\end{equation}
Downstream matchers use both vector similarity and raw text, so each super-record maintains a dual representation. In the quotient graph $G'_i=(V'_i,E'_i)$, contraction removes all internal edges of $H_j$ and merges parallel boundary edges in $E_i$ into single undecided edges scored by unit centroids $\mathbf{e}_{S_j}$. In PLM and LLM prompts, $S_j$ is serialized through its single \emph{medoid record} $r^\ast(S_j)=\argmax_{v\in H_j}\langle\mathbf{e}_v,\mathbf{e}_{S_j}\rangle$ at the same token length $L$ as one tuple. If $\mathcal{H}_i=\{H_1,\dots,H_g\}$ covers fraction $c_i=\frac{1}{|B_i|}\sum_{j=1}^g |H_j|$ with mean size $\bar{s}_i\ge 2$ ($c_i=0$ if $g=0$) and merges $\Delta E_{\mathrm{par}}\ge 0$ parallel cut edges, then
\begin{equation}
\label{eq:quotient-edges}
\begin{split}
|V'_i|\;&=\;|B_i|\bigl(1-c_i(1-1/\bar{s}_i)\bigr),\\
|E'_i|\;&=\;|E_i|-\sum_{j=1}^{g}\binom{|H_j|}{2}-\Delta E_{\mathrm{par}}.
\end{split}
\end{equation}
At $c_i=0.8$ and $\bar{s}_i=4$ on $100$ records, active nodes fall to $|V'_i|=40$ and worst-case pairs drop $6.3\times$ ($4{,}950\to 780$) before any model call. Using the medoid preserves natural text without tuple concatenation. Records outside every extracted clique stay as individual nodes (labeled \emph{records w/o ACCs} in Figure~\ref{fig:overview}), so $B'_i$ mixes super-records with singletons and plugs directly into PLM~\cite{Li_2020,mudgal2018deep}, LLM~\cite{peeters2024entitymatchingllm,fu2025incontextclusteringbasedentityresolution}, or crowdsourced matchers~\cite{chai2016cost,das2017falcon} (\S\ref{sec:exp_generality}).

\subsection{Matching Step}
\label{matching}

Once Pre-Matching compresses $B_i$ into quotient graph $G'_i$ on $B'_i$, {\sf CohesER} resolves the remaining uncertain edges via zero-shot in-context LLM clustering~\cite{narayan2022fmwrangle,peeters2024entitymatchingllm}. A \textbf{Question Selection Strategy ({\sf QSS})} drives batch selection on an \emph{unresolved graph} $G_{\mathrm{unr}}\leftarrow G'_i$, which retains an edge $(a,b)$ iff the system has not yet decided whether $a$ and $b$ represent the same entity or different entities. For each batch $Q$, our prompt lists $Q$'s $0$-indexed serialized records and asks for a JSON 2D integer array partitioning $\{0,\dots,|Q|-1\}$ without reasoning text, keeping output tokens tiny (via a fixed zero-shot JSON prompt).

\spara{Question Selection Strategy ({\sf QSS}).}
Each active node $x\in V(G_{\mathrm{unr}})$ tracks undecided neighbors $\mathrm{unr}(x)$, confirmed non-matches $\mathrm{neg}(x)$, and member IDs $\mathrm{clone}(x)$ ($|\mathrm{clone}(x)|=1$ for singletons and $|H_j|$ for super-records). For each $(a,b)\in E(G_{\mathrm{unr}})$ with prior match score $p_{ab}=\max(0,\langle\mathbf{e}_a,\mathbf{e}_b\rangle)\in[0,1]$, resolving $(a,b)$ brings two expected gains.
If $a\equiv b$ (weight $p_{ab}$), contracting $(a,b)$ removes $(a,b)$ plus $|\mathrm{unr}(a)\cap\mathrm{unr}(b)|$ parallel edges to shared undecided neighbors. This shrinks $E(G_{\mathrm{unr}})$, cuts future LLM calls, and merges split subgraphs of one entity.
If $a\not\equiv b$ (weight $1-p_{ab}$), one prompt settles all $|\mathrm{clone}(a)|\cdot|\mathrm{clone}(b)|$ record pairs across the two groups and updates $\mathrm{neg}(\cdot)$ to prune later links. Adding both expected gains gives the positive edge utility
\begin{equation}
\label{eq:value}
\begin{split}
\text{value}(a,b)\;=\;&p_{ab}\cdot\bigl(1+|\mathrm{unr}(a)\cap\mathrm{unr}(b)|\bigr)\\
&+\;(1-p_{ab})\cdot|\mathrm{clone}(a)|\cdot|\mathrm{clone}(b)|.
\end{split}
\end{equation}
Algorithm~\ref{alg:QSS} starts each batch $Q$ (up to capacity $\kappa$) at the edge $(a^\ast,b^\ast)$ with maximum utility and repeatedly adds the frontier neighbor $c\in N_{G_{\mathrm{unr}}}(Q)\setminus Q$ maximizing
\begin{equation}
\label{eq:value-gain}
\Delta(Q,c)\;=\;\sum_{x\in Q,\;(c,x)\in E(G_{\mathrm{unr}})}\text{value}(c,x),
\end{equation}
until $|Q|=\kappa$ or the frontier is empty. Every LLM query thus stays on one connected neighborhood.

\begin{algorithm}[t]
\small
\caption{Question Selection Strategy ({\sf QSS})}
\label{alg:QSS}
\begin{flushleft}
{\bf Input:} Graph $G_{\mathrm{unr}}=(V,E)$; scores $\{p_{ab}\}$; batch capacity $\kappa$.\\
{\bf Output:} Connected query batch $Q$ ($|Q|\le\kappa$).
\end{flushleft}
\begin{algorithmic}[1]
    \STATE Compute $\text{value}(a,b)$ for all $(a,b)\in E$ \hfill \COMMENT{Eq.~\eqref{eq:value}}
    \STATE $(a^\ast,b^\ast)\leftarrow\argmax_{(a,b)\in E}\text{value}(a,b)$;\; $Q\leftarrow\{a^\ast,b^\ast\}$
    \WHILE{$|Q|<\kappa$}
        \STATE $F\leftarrow N_{G_{\mathrm{unr}}}(Q)\setminus Q$ \hfill \COMMENT{frontier of $Q$}
        \IF{$F=\emptyset$} \STATE \textbf{break} \ENDIF
        \STATE $c^\ast\leftarrow\argmax_{c\in F}\Delta(Q,c)$;\; $Q\leftarrow Q\cup\{c^\ast\}$
    \ENDWHILE
    \RETURN $Q$
\end{algorithmic}
\end{algorithm}

\begin{algorithm}[t]
\small
\caption{{\sf End-to-End CohesER Framework}}
\label{alg:end2end}
\begin{flushleft}
{\bf Input:} Record set $\mathcal{R}$; batch capacity $\kappa$.\\
{\bf Output:} Entity partition $\mathbb{P}$ of $\mathcal{R}$ (Definition~\ref{def:er}).
\end{flushleft}
\begin{algorithmic}[1]
    \STATE Encode $\mathcal{R}$ with \kw{Bge-m3} and hash into LSH blocks $\mathbb{B}$;\; $\mathbb{P}\leftarrow\emptyset$
    \FOR{\textbf{each} block $B_i\in\mathbb{B}$ \textbf{in parallel}}
        \STATE Induce $G_i$ on $B_i$;\; $\mathcal{H}_i\leftarrow\text{Algorithm~\ref{alg:acc}}(G_i)$ \hfill \COMMENT{Pre-Matching}
        \STATE Contract $\mathcal{H}_i$ into super-records to form $G'_i$;\; $G_{\mathrm{unr}}\leftarrow G'_i$
        \WHILE{$E(G_{\mathrm{unr}})\neq\emptyset$}
            \STATE $Q\leftarrow\textsf{QSS}(G_{\mathrm{unr}},\{p_{ab}\},\kappa)$;\; $\mathcal{P}_Q\leftarrow\textsc{LLMCluster}(Q)$
            \STATE Add non-match pairs of $\mathcal{P}_Q$ to $\mathrm{neg}(\cdot)$; delete from $G_{\mathrm{unr}}$
            \FOR{each cluster $C\in\mathcal{P}_Q$ with $|C|>1$}
                \STATE Contract $C\to v_C$: $\mathrm{clone}(v_C)\leftarrow\bigcup_{x\in C}\mathrm{clone}(x)$
                \STATE $\mathrm{neg}(v_C)\leftarrow\bigcup_{x\in C}\mathrm{neg}(x)$
                \STATE $\mathrm{unr}(v_C)\leftarrow(\bigcup_{x\in C}\mathrm{unr}(x))\setminus(C\cup\mathrm{neg}(v_C))$
                \STATE Update centroid $\mathbf{e}_{v_C}$ and scores $p_{v_C,z}$ for $z\in\mathrm{unr}(v_C)$
            \ENDFOR
        \ENDWHILE
        \STATE $\mathbb{P}\leftarrow\mathbb{P}\cup\{\mathrm{clone}(v)\}_{v\in V(G_{\mathrm{unr}})}$
    \ENDFOR
    \RETURN $\mathbb{P}$
\end{algorithmic}
\end{algorithm}

Algorithm~\ref{alg:end2end} runs all disjoint blocks $B_i\in\mathbb{B}$ in parallel and preserves the partition invariant $\bigsqcup_{v\in V(G_{\mathrm{unr}})}\mathrm{clone}(v)=B_i$. Nodes in $Q$ are listed in the order added from the frontier so nearby records appear side by side in the prompt, reducing errors from switching context~\cite{fu2025incontextclusteringbasedentityresolution} (invalid JSON outputs trigger a bounded retry). Given $\mathcal{P}_Q$, three rules update $G_{\mathrm{unr}}$. First, pairs $(x,y)\in C_\ell\times C_{\ell'}$ ($\ell\neq\ell'$) enter $\mathrm{neg}(\cdot)$ and are removed from $G_{\mathrm{unr}}$. Second, each cluster $C\in\mathcal{P}_Q$ with $|C|>1$ contracts into $v_C$, removing $C\cup\mathrm{neg}(v_C)$ from $\mathrm{unr}(v_C)$ and updating neighbors' $\mathrm{unr}$ and $\mathrm{neg}$ sets symmetrically to enforce transitivity and negative transitivity without self-loops. Third, recomputing $\mathbf{e}_{v_C}$ over $\mathrm{clone}(v_C)$ updates $p_{v_C,z}$ for $z\in\mathrm{unr}(v_C)$. Because $|Q|\ge 2$ removes at least $(a^\ast,b^\ast)$, $|E(G_{\mathrm{unr}})|$ drops strictly in every round.

\spara{Cost and Complexity Analysis.}
Let each serialized tuple (or medoid $r^\ast(S_j)$) take $L$ tokens. Pre-Matching runs in fast CPU time (Eq.~\eqref{eq:complexity}) at $0$ API tokens, cutting pairwise matcher calls and tokens on $G'_i$ by exact factor $|E'_i|/|E_i|$ (Eq.~\eqref{eq:quotient-edges}). For in-context clustering on a block of $n_b=|B_i|\ge 2$ records, each {\sf QSS} batch $Q$ ($|Q|\le\kappa$) spends $O(|Q|L)$ input tokens and $O(|Q|)$ output tokens for cluster IDs to settle all $|E(G_{\mathrm{unr}}[Q])|$ induced edges at once (up to $\binom{\kappa}{2}$ edges, saving $(\kappa-1)\times$ tokens per edge over pairwise prompts). We compare call counts with {\sf LLM-CER}~\cite{fu2025incontextclusteringbasedentityresolution} (set size $S_s\approx\kappa$) in three cases.
{\bf (1)}~\emph{One entity ($n_b$ duplicates):} {\sf LLM-CER} carries one representative per batch and needs at least $\lceil(n_b-1)/(S_s-1)\rceil$ calls. When all edges meet $\tau_{\mathrm{abs}}$, Algorithm~\ref{alg:acc} contracts all $n_b$ records into one super-record at $0$ LLM calls and $0$ tokens.
{\bf (2)}~\emph{All singletons ($n_b$ distinct entities):} {\sf LLM-CER} spends $\lceil n_b/S_s\rceil$ initial calls before checking across batches, while {\sf QSS} queries $G_{\mathrm{unr}}$ directly and settles $|Q|-1$ to $\binom{\kappa}{2}$ edges per call (at least $\lceil|E(G_{\mathrm{unr}})|/\binom{\kappa}{2}\rceil$ calls on dense regions).
{\bf (3)}~\emph{Mixed block:} Contracting $g$ cliques of sizes $m_1,\dots,m_g$ alongside $r$ singletons cuts active nodes from $n_b$ to $n'_b=g+r=n_b\bigl(1-c_i(1-1/\bar{s}_i)\bigr)$ and undecided pairs from $\binom{n_b}{2}$ to at most $\binom{n'_b}{2}$. This directly explains the token savings and sublinear scaling with block size in \S\ref{sec:exp_scalability}.

\section{Experimental Results}
\label{sec:exp}

We evaluate {\sf CohesER} on nine public benchmarks~\cite{fu2025incontextclusteringbasedentityresolution} around four questions: (1)~how {\sf ACC} compares with classical dense structures in purity, Coverage, and stability (\S\ref{sec:exp_structure}), (2)~how much Pre-Matching speeds up different PLM and LLM matchers (\S\ref{sec:exp_generality}), (3)~how {\sf CohesER} performs end to end alongside {\sf QSS} ablations and different LLM backbones (\S\ref{sec:exp_main_results}), and (4)~how {\sf CohesER} scales with dataset size $N$ and maximum block size $B_{\max}$ (\S\ref{sec:exp_scalability}).

\subsection{Experimental Setup}
\label{sec:exp_setup}

\stitle{Datasets.}
Table~\ref{tab:datasets} lists our nine ER benchmarks~\cite{fu2025incontextclusteringbasedentityresolution} across four groups:
(1)~dirty citation tables (\emph{Cora}, \emph{Citeseer}, \emph{DBLP-Google}~\cite{mudgal2018deep}) with noisy text fields,
(2)~datasets from one source with large blocks (\emph{Sigmod-Alaska}~\cite{crescenzi2021alaska}, settlement dataset \emph{AS}~\cite{saeedi2017comparative}, and \emph{Song}) holding hundreds to thousands of records per block,
(3)~e-commerce catalogs across two sources (\emph{Amazon-Google}, \emph{Walmart-Amazon}~\cite{mudgal2018deep}) with low entity dispersion ($E_d=\text{\#Rec./\#Ent.}\approx 2$) and mismatched attributes, and
(4)~\emph{Music}~\cite{saeedi2017comparative} (19.3K table in main results, plus 10K--100K corpus subsets in \S\ref{sec:exp_scalability}).

\begin{table}[t]
\caption{Benchmark statistics ($E_d=\text{\#Rec./\#Ent.}$: entity dispersion; attribute types T: text, N: numeric, C: categorical).}
\label{tab:datasets}
\centering
\scriptsize
\setlength{\tabcolsep}{2.2pt}
\begin{tabular*}{\columnwidth}{@{\extracolsep{\fill}}llccccl@{}}
\toprule
\textbf{Dataset} & \textbf{Domain} & \textbf{\#Rec.} & \textbf{\#Ent.} & \textbf{$E_d$} & \textbf{\#Attr.} & \textbf{Attr.\ Types} \\
\midrule
\emph{Cora}           & Citation    & 1.29K & 0.11K & $\approx\!12$ & 12 & T(12) \\
\emph{Citeseer}       & Citation    & 9.13K & 2.49K & $\approx\!4$  &  6 & T(4), N(1), C(1) \\
\emph{DBLP-Google}    & Citation    & 7.63K & 2.35K & $\approx\!3$  &  4 & T(3), N(1) \\
\emph{Sigmod-Alaska}  & Product     & 12.0K & 1.48K & $\approx\!8$  &  9 & T(9) \\
\emph{AS}             & Geography   & 2.26K & 0.33K & $\approx\!7$  &  1 & T(1) \\
\emph{Song}           & Music       & 4.85K & 1.19K & $\approx\!4$  &  7 & T(4), N(3) \\
\emph{Music}          & Music       & 19.3K & 10.0K & $\approx\!2$  &  6 & T(4), N(1), C(1) \\
\emph{Amazon-Google}  & Software    & 2.16K & 0.99K & $\approx\!2$  &  3 & T(2), N(1) \\
\emph{Walmart-Amazon} & Electronics & 1.81K & 0.85K & $\approx\!2$  &  5 & T(3), N(1), C(1) \\
\bottomrule
\end{tabular*}
\end{table}

\stitle{Baselines.}
We compare against six LLM and PLM matchers. For zero-shot and few-shot LLM methods, \kw{LLM-CER}~\cite{fu2025incontextclusteringbasedentityresolution} runs recursive in-context clustering, \kw{ComEM}~\cite{wang2025match} combines local ranking with top-$k$ pairwise prompts, and \kw{BQ}~\cite{fan2024cost} packs multiple pair questions per prompt. For supervised PLM methods, we test fine-tuned \kw{Ditto}~\cite{Li_2020}, \kw{EM-Transformer}~\cite{brunner2020entity}, and \kw{DeepMatcher}~\cite{mudgal2018deep}. Section~\ref{sec:exp_generality} pairs Pre-Matching with \kw{Ditto}, \kw{EM-Transformer}, \kw{ComEM}, and \kw{LLM-CER}. Next, \S\ref{sec:exp_main_results} compares {\sf CohesER} with \kw{ComEM} and \kw{LLM-CER} on all nine datasets, while \S\ref{sec:exp_scalability} evaluates scaling against \kw{LLM-CER}, \kw{ComEM}, \kw{BQ}, \kw{Ditto}, and \kw{DeepMatcher} under shared settings~\cite{fu2025incontextclusteringbasedentityresolution}.

\stitle{Metrics.}
We measure clustering quality with Clustering Accuracy (\textsc{Acc}, small caps, distinct from {\sf ACC}) and the FP-measure (FP), and efficiency with API cost (Cost, USD) and wall-clock time (Time). Given true partition $\mathbb{Y}=\{\mathcal{Y}_1,\dots,\mathcal{Y}_m\}$ and predicted partition $\mathbb{X}=\{\mathcal{X}_1,\dots,\mathcal{X}_n\}$ of $\mathcal{R}$ ($|\mathcal{R}|=\sum_i|\mathcal{X}_i|=\sum_j|\mathcal{Y}_j|$), let $\Pi$ be the set of one-to-one partial matchings between $\mathbb{X}$ and $\mathbb{Y}$ (maps $\pi:\mathbb{X}\!\to\!\mathbb{Y}\cup\{\emptyset\}$ injective on $\pi^{-1}(\mathbb{Y})$). Solved by the Hungarian algorithm,
\begin{equation}
\label{eq:acc}
\textsc{Acc}(\mathbb{X},\mathbb{Y})=\frac{1}{|\mathcal{R}|}\max_{\pi\in\Pi}\sum_{\mathcal{X}_i\in\mathbb{X}}\bigl|\mathcal{X}_i\cap\pi(\mathcal{X}_i)\bigr|.
\end{equation}
Because $\pi$ is one-to-one, splitting one entity into two pure clusters counts only the larger one toward \textsc{Acc}. Purity (fraction of each predicted cluster from one entity) and inverse purity (\textit{inv-purity}, fraction of each true entity in one cluster) are
\begin{align}
\label{eq:purity}
\textit{purity}(\mathbb{X},\mathbb{Y}) &= \frac{1}{|\mathcal{R}|}\sum_{\mathcal{X}_i\in\mathbb{X}}\max_{\mathcal{Y}_j\in\mathbb{Y}}\bigl|\mathcal{X}_i\cap\mathcal{Y}_j\bigr|,\\
\label{eq:inv-purity}
\textit{inv-purity}(\mathbb{X},\mathbb{Y}) &= \frac{1}{|\mathcal{R}|}\sum_{\mathcal{Y}_j\in\mathbb{Y}}\max_{\mathcal{X}_i\in\mathbb{X}}\bigl|\mathcal{Y}_j\cap\mathcal{X}_i\bigr|,
\end{align}
and their harmonic mean defines the FP-measure:
\begin{equation}
\label{eq:fp-measure}
\textit{FP}(\mathbb{X},\mathbb{Y})=\frac{2\,\textit{purity}\cdot\textit{inv-purity}}{\textit{purity}+\textit{inv-purity}}.
\end{equation}
For standalone structure checks (Tables~\ref{tab:hcc_comparison}, \ref{tab:exp_structure}, \ref{tab:k_sweep}), let $\mathcal{P}(\mathbb{X})=\bigcup_{\mathcal{X}_i\in\mathbb{X}}\binom{\mathcal{X}_i}{2}$ (and $\mathcal{P}(\mathbb{Y})$ similarly) be pairs inside clusters. Pairwise precision $P$, recall $R$, and F1 ($0$ if $\mathcal{P}(\mathbb{X})\cap\mathcal{P}(\mathbb{Y})=\emptyset$) are
\begin{equation}
\label{eq:pairwise-f1}
\begin{split}
P&=\frac{|\mathcal{P}(\mathbb{X})\cap\mathcal{P}(\mathbb{Y})|}{|\mathcal{P}(\mathbb{X})|},\quad
R=\frac{|\mathcal{P}(\mathbb{X})\cap\mathcal{P}(\mathbb{Y})|}{|\mathcal{P}(\mathbb{Y})|},\\
\textit{F1}&=\frac{2PR}{P+R}.
\end{split}
\end{equation}
We also report Coverage (the fraction of records contracted into super-records) in \S\ref{sec:exp_structure} and LLM call counts in \S\ref{sec:exp_main_results}--\S\ref{sec:exp_scalability}.

\stitle{Implementation.}
All methods run in Python on a Linux server (2.20\,GHz CPU, 128\,GB RAM). LLM methods use \kw{GPT-5.4-mini} at temperature $0$ by default. {\sf QSS} uses batch capacity $\kappa=10$ (\kw{GPT-5.4} and \kw{GPT-5.5} are tested in Exp~4.3), and \kw{LLM-CER} keeps its tuned set size $S_s=9$~\cite{fu2025incontextclusteringbasedentityresolution}. Supervised PLM baselines (\kw{Ditto}, \kw{EM-Transformer}, \kw{DeepMatcher}) are fine-tuned on $80\%$ of labeled pairs per dataset~\cite{fu2025incontextclusteringbasedentityresolution}, with PLM cost in Figure~\ref{fig:scalability_N}(b) converted from cloud A40 GPU hours. {\sf ACC} fixes $\tau_c=3$ and $k_{\mathrm{abs}}=0.75$ on all benchmarks, computing $\tau_{\mathrm{abs}}$ in each block via Eq.~\eqref{eq:sampled-floor}. Results average five runs (std.\ $<0.004$ in \textsc{Acc} and FP). Code and data will be publicly released.

\subsection{Cohesive Structure: Choice and Robustness}
\label{sec:exp_structure}

\begin{table*}[t]
\caption{Comparison of six dense structures in Pairwise F1, \textsc{Acc}, Coverage, and extraction Time across nine benchmarks (Cite.: \emph{Citeseer}, DBLP: \emph{DBLP-Google}, Alas.: \emph{Sigmod-Alaska}, AG: \emph{Amazon-Google}, WA: \emph{Walmart-Amazon}). Classical models use validation cutoffs per dataset, whereas {\sf ACC} uses fixed defaults ($\tau_c{=}3$, $k_{\mathrm{abs}}{=}0.75$).}
\label{tab:exp_structure}
\centering
\scriptsize
\begin{tabular*}{\textwidth}{@{\extracolsep{\fill}}llccccccccc@{}}
\toprule
\textbf{Metric} & \textbf{Structure} & \emph{Cora} & \emph{Cite.} & \emph{DBLP} & \emph{Alas.} & \emph{AS} & \emph{Song} & \emph{Music} & \emph{AG} & \emph{WA} \\
\midrule
\multirow{6}{*}{\textbf{F1}}
 & $k$-core           & 0.481 & 0.001 & 0.001 & 0.005 & 0.023 & 0.004 & 0.000 & 0.002 & 0.003 \\
 & $k$-truss          & 0.480 & 0.001 & 0.001 & 0.005 & 0.023 & 0.004 & 0.000 & 0.003 & 0.003 \\
 & clique             & 0.791 & 0.346 & 0.143 & 0.040 & 0.152 & 0.408 & 0.064 & 0.094 & 0.142 \\
 & $n$-clan           & 0.690 & 0.345 & 0.145 & 0.040 & 0.201 & 0.404 & 0.064 & 0.095 & 0.134 \\
 & $k$-plex           & 0.785 & 0.346 & 0.143 & 0.040 & 0.156 & 0.408 & 0.064 & 0.094 & 0.143 \\
 & \textbf{{\sf ACC}} & \textbf{0.806} & \textbf{0.701} & \textbf{0.695} & \textbf{0.406} & \textbf{0.588} & \textbf{0.618} & \textbf{0.742} & \textbf{0.646} & \textbf{0.670} \\
\midrule
\multirow{6}{*}{\textbf{\textsc{Acc}}}
 & $k$-core           & 0.678 & 0.382 & 0.239 & 0.068 & 0.351 & 0.409 & 0.294 & 0.463 & 0.428 \\
 & $k$-truss          & 0.680 & 0.385 & 0.240 & 0.068 & 0.338 & 0.486 & 0.299 & 0.520 & 0.433 \\
 & clique             & \textbf{0.878} & 0.968 & \textbf{0.967} & \textbf{0.987} & \textbf{0.894} & 0.934 & \textbf{0.996} & \textbf{0.767} & \textbf{0.741} \\
 & $n$-clan           & 0.796 & 0.961 & 0.966 & 0.986 & 0.892 & 0.926 & 0.995 & 0.756 & 0.721 \\
 & $k$-plex           & 0.874 & 0.968 & 0.966 & \textbf{0.987} & \textbf{0.894} & 0.934 & \textbf{0.996} & 0.763 & 0.737 \\
 & \textbf{{\sf ACC}} & 0.758 & \textbf{0.991} & 0.868 & 0.288 & 0.696 & \textbf{0.990} & 0.916 & 0.386 & 0.563 \\
\midrule
\multirow{6}{*}{\textbf{Coverage}}
 & $k$-core           & 0.912 & \textbf{0.846} & 0.767 & 0.958 & 0.704 & \textbf{0.823} & \textbf{0.733} & \textbf{0.585} & \textbf{0.628} \\
 & $k$-truss          & \textbf{0.932} & \textbf{0.846} & \textbf{0.774} & 0.962 & \textbf{0.727} & 0.615 & 0.728 & 0.500 & 0.623 \\
 & clique             & 0.892 & 0.273 & 0.088 & 0.031 & 0.270 & 0.365 & 0.030 & 0.324 & 0.390 \\
 & $n$-clan           & 0.911 & 0.280 & 0.088 & 0.031 & 0.285 & 0.371 & 0.031 & 0.334 & 0.410 \\
 & $k$-plex           & 0.902 & 0.273 & 0.088 & 0.031 & 0.272 & 0.366 & 0.030 & 0.328 & 0.394 \\
 & \textbf{{\sf ACC}} & 0.927 & 0.381 & 0.371 & \textbf{0.979} & 0.671 & 0.291 & 0.126 & 0.300 & 0.153 \\
\midrule
\multirow{6}{*}{\textbf{Time (s)}}
 & $k$-core           & 0.388 & 0.177 & 0.189 & 60.21 & 0.282 & 0.069 & 0.141 & 0.043 & 0.012 \\
 & $k$-truss          & 1.178 & 0.126 & 0.204 & 642.6 & 1.328 & 0.044 & 0.131 & 0.059 & 0.009 \\
 & clique             & 0.586 & \textbf{0.033} & \textbf{0.127} & 4.447 & 0.241 & \textbf{0.015} & \textbf{0.072} & \textbf{0.022} & \textbf{0.004} \\
 & $n$-clan           & 0.635 & 0.071 & 12.08 & \textbf{1.607} & 1.140 & 0.026 & 7.783 & 3.790 & 0.048 \\
 & $k$-plex           & 0.588 & 0.039 & 0.374 & 2.205 & 0.272 & \textbf{0.015} & 0.117 & 0.028 & 0.006 \\
 & \textbf{{\sf ACC}} & \textbf{0.208} & 0.250 & 0.210 & 44.07 & \textbf{0.157} & 0.102 & 0.309 & 0.051 & 0.034 \\
\bottomrule
\end{tabular*}
\end{table*}

\begin{table*}[t]
\caption{Sensitivity to core and size threshold $\tau_c\in\{3,6,10\}$ at $k_{\mathrm{abs}}{=}0.75$, comparing {\sf ACC} against $k$-core and clique.}
\label{tab:k_sweep}
\centering
\scriptsize
\begin{tabular*}{\textwidth}{@{\extracolsep{\fill}}lcccccccccccc@{}}
\toprule
\multirow{2}{*}{\textbf{Dataset}} & \multicolumn{3}{c}{\textbf{$k$-core F1}} & \multicolumn{3}{c}{\textbf{clique F1}} & \multicolumn{3}{c}{\textbf{{\sf ACC} F1}} & \multicolumn{3}{c}{\textbf{{\sf ACC} Coverage}} \\
\cmidrule(lr){2-4}\cmidrule(lr){5-7}\cmidrule(lr){8-10}\cmidrule(lr){11-13}
 & $\tau_c{=}3$ & 6 & 10 & 3 & 6 & 10 & 3 & 6 & 10 & 3 & 6 & 10 \\
\midrule
\emph{Cora}           & 0.473 & 0.481 & 0.478 & 0.785 & 0.782 & 0.774 & \textbf{0.806} & \textbf{0.800} & \textbf{0.791} & 0.927 & 0.899 & 0.858 \\
\emph{Citeseer}       & 0.001 & 0.001 & 0.001 & 0.346 & 0.124 & 0.050 & \textbf{0.701} & \textbf{0.481} & \textbf{0.432} & 0.381 & 0.058 & 0.003 \\
\emph{DBLP-Google}    & 0.001 & 0.001 & 0.001 & 0.143 & 0.113 & 0.096 & \textbf{0.695} & \textbf{0.605} & \textbf{0.543} & 0.371 & 0.204 & 0.106 \\
\emph{Sigmod-Alaska}  & 0.005 & 0.005 & 0.006 & 0.040 & 0.039 & 0.038 & \textbf{0.406} & \textbf{0.406} & \textbf{0.406} & 0.979 & 0.979 & 0.979 \\
\emph{AS}             & 0.021 & 0.023 & 0.027 & 0.152 & 0.144 & 0.189 & \textbf{0.588} & \textbf{0.569} & \textbf{0.548} & 0.671 & 0.604 & 0.543 \\
\emph{Song}           & 0.003 & 0.003 & 0.003 & 0.408 & 0.282 & 0.117 & \textbf{0.618} & \textbf{0.471} & \textbf{0.399} & 0.291 & 0.082 & 0.004 \\
\emph{Music}          & 0.000 & 0.000 & 0.000 & 0.064 & 0.001 & 0.000 & \textbf{0.742} & \textbf{0.683} & \textbf{0.681} & 0.126 & 0.016 & 0.010 \\
\emph{Amazon-Google}  & 0.002 & 0.002 & 0.003 & 0.094 & 0.071 & 0.075 & \textbf{0.646} & \textbf{0.642} & \textbf{0.642} & 0.300 & 0.221 & 0.177 \\
\emph{Walmart-Amazon} & 0.003 & 0.003 & 0.003 & 0.142 & 0.104 & 0.086 & \textbf{0.670} & \textbf{0.649} & \textbf{0.640} & 0.153 & 0.055 & 0.022 \\
\bottomrule
\end{tabular*}
\end{table*}

\stitle{Exp~2.1: {\sf ACC} balances Coverage and Pairwise F1.}
We first test Pre-Matching alone on all nine benchmarks, treating uncontracted records as singletons (Table~\ref{tab:exp_structure}).
Although all five classical models tune cutoffs per dataset while {\sf ACC} uses fixed defaults, {\sf ACC} wins F1 on every benchmark, including \emph{Citeseer} ($0.701$ vs.\ $0.346$), \emph{DBLP-Google} ($0.695$ vs.\ $0.145$), \emph{Sigmod-Alaska} ($0.406$ vs.\ $0.040$), and \emph{Music} ($0.742$ vs.\ $0.064$). It also tops clique in \textsc{Acc} on \emph{Citeseer} ($0.991$) and \emph{Song} ($0.990$), exceeds clique Coverage on six tables, and finishes under $0.31$\,s on eight datasets (fastest on \emph{Cora} at $0.208$\,s and \emph{AS} at $0.157$\,s). On \emph{Sigmod-Alaska}, {\sf ACC} ($44.1$\,s, $97.9\%$ Coverage) outpaces $k$-core ($60.2$\,s) and runs $14.6\times$ faster than $k$-truss ($642.6$\,s), whereas clique, $n$-clan, and $k$-plex take $1.6$--$4.4$\,s only because high cutoffs prune almost all edges and cover just $3.1\%$ of records.
In dense blocks, clique and $k$-plex need strict global cutoffs that score $0.967$--$0.996$ \textsc{Acc} on the small $3\%$--$9\%$ contracted subset on \emph{DBLP-Google}, \emph{Sigmod-Alaska}, and \emph{Music} while leaving $>91\%$ uncontracted ($\text{F1}\le 0.143$), whereas $k$-core and $k$-truss chain distinct entities ($\text{F1}\le 0.023$ on eight datasets). Where standalone \textsc{Acc} is lower ($0.288$ on \emph{Sigmod-Alaska}), minimum edge admission splits large entities into pure subgraphs that merge downstream to $0.609$ \textsc{Acc} and best $0.759$ FP (Table~\ref{tab:exp_main}).

\begin{figure}[t]
\centering
\includegraphics[width=0.94\columnwidth]{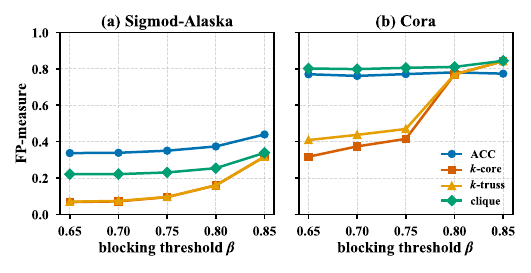}
\caption{Sensitivity to blocking threshold $\beta$. Estimating $\tau_{\mathrm{abs}}$ per block keeps {\sf ACC} stable across $\beta\in[0.65,0.85]$.}
\label{fig:threshold_robustness}
\end{figure}

\stitle{Exp~2.2: Parameter stability under shared defaults.}
To test stability without tuning per dataset, Figure~\ref{fig:threshold_robustness} varies $\beta\in[0.65,0.85]$ on noisy \emph{Sigmod-Alaska} and dense \emph{Cora}. Both $k$-core and $k$-truss swing by up to $0.53$ FP ($0.31\to 0.84$ on \emph{Cora}) as low $\beta$ adds bridges across entities. Clique stays pure on dense \emph{Cora} ($\approx\!0.80$--$0.85$) yet trails {\sf ACC} by $>0.10$ FP across all $\beta$ on \emph{Sigmod-Alaska}. Computing $\tau_{\mathrm{abs}}$ in each block keeps {\sf ACC} within $0.02$ on \emph{Cora} and $0.10$ on \emph{Sigmod-Alaska}.
Table~\ref{tab:k_sweep} further shows that {\sf ACC} leads F1 for all $\tau_c\in\{3,6,10\}$ on every dataset ($0.806\to 0.791$ on \emph{Cora} and flat at $0.406$/$0.979$ on \emph{Sigmod-Alaska}, whose duplicates sit in cores $c(v)\ge 10$). Raising $\tau_c$ cuts Coverage sharply on tables with smaller entities such as \emph{Citeseer} ($0.381\to 0.003$) and \emph{Song} ($0.291\to 0.004$), supporting our shared defaults $\tau_c=3$ and $k_{\mathrm{abs}}=0.75$.

\subsection{Generality of Pre-Matching}
\label{sec:exp_generality}

\begin{table}[t]
\caption{Generality of Pre-Matching (PM) across PLM and LLM matchers. Spd.\ is the geometric mean of $\text{Time(w/o)}/\text{Time(w/)}$ across datasets (PLM rows average labeled benchmarks; LLM rows average all nine benchmarks).}
\label{tab:exp_generality_main}
\centering
\scriptsize
\setlength{\tabcolsep}{2.2pt}
\begin{tabular*}{\columnwidth}{@{\extracolsep{\fill}}lccccccc@{}}
\toprule
\multirow{2}{*}{\textbf{Matcher}} & \multicolumn{2}{c}{\textbf{Mean \textsc{Acc}}} & \multicolumn{2}{c}{\textbf{Mean FP}} & \multirow{2}{*}{\textbf{Spd.}} & \multicolumn{2}{c}{\textbf{Mean Time (s)}} \\
\cmidrule(lr){2-3}\cmidrule(lr){4-5}\cmidrule(lr){7-8}
 & w/o & w/ PM & w/o & w/ PM & & w/o & w/ PM \\
\midrule
\kw{Ditto}~\cite{Li_2020}          & 0.602 & \textbf{0.621} & 0.734 & \textbf{0.748} & $4.9\times$ & 176.8  & \textbf{32.1}   \\
\kw{EM-Trans.}~\cite{brunner2020entity} & 0.614 & \textbf{0.621} & 0.728 & \textbf{0.748} & $6.6\times$ & 502.9  & \textbf{35.1}   \\
\midrule
\kw{ComEM}~\cite{wang2025match}    & 0.556 & \textbf{0.628} & 0.720 & \textbf{0.743} & $4.9\times$ & 1422.3 & \textbf{441.2}  \\
\kw{LLM-CER}~\cite{fu2025incontextclusteringbasedentityresolution} & \textbf{0.676} & 0.630 & \textbf{0.806} & 0.756 & $6.5\times$ & 3760.4 & \textbf{1086.0} \\
\bottomrule
\end{tabular*}
\end{table}

\stitle{Exp~3.1: Acceleration across matchers.}
Next, we isolate Pre-Matching from {\sf QSS} by placing it unchanged ahead of fine-tuned PLMs (\kw{Ditto}, \kw{EM-Transformer}) and zero-shot LLMs (\kw{ComEM}, \kw{LLM-CER}) with weights and prompts fixed.
Table~\ref{tab:exp_generality_main} shows geometric mean speedups of $4.9\times$--$6.6\times$ across all four matchers. For fine-tuned PLMs, Pre-Matching reduces mean time from $176.8$\,s to $32.1$\,s on \kw{Ditto} ($4.9\times$) and from $502.9$\,s to $35.1$\,s on \kw{EM-Transformer} ($6.6\times$), lifting both to $0.621$ \textsc{Acc} and $0.748$ FP. With pairwise \kw{ComEM}, mean time drops from $1{,}422.3$\,s to $441.2$\,s ($4.9\times$) and \textsc{Acc} rises by $7.2$ points ($0.556\to 0.628$) by merging clear duplicates into one medoid super-record before pairwise checks. Under \kw{LLM-CER}, fixed batching ignores super-record sizes and dips from $0.676$/$0.806$ to $0.630$/$0.756$, though mean time still falls $3.5\times$ ($3{,}760.4\,\text{s}\to 1{,}086.0\,\text{s}$). Pairing Pre-Matching with {\sf QSS} in {\sf CohesER} restores quality to $0.677$ \textsc{Acc} and $0.801$ FP and lowers mean time further to $932.1$\,s (\S\ref{sec:exp_main_results}).

\subsection{End-to-End Evaluation and Ablation}
\label{sec:exp_main_results}

\begin{table}[t]
\caption{End-to-end comparison across nine benchmarks.}
\label{tab:exp_main}
\centering
\scriptsize
\setlength{\tabcolsep}{3pt}
\begin{tabular*}{\columnwidth}{@{\extracolsep{\fill}}llcccc@{}}
\toprule
\textbf{Dataset} & \textbf{Method} & \textbf{\textsc{Acc}} & \textbf{FP} & \textbf{Cost (\$)} & \textbf{Time (s)} \\
\midrule
\multirow{3}{*}{\emph{Cora}}
 & \kw{ComEM}            & 0.565 & 0.740 & 4.440 & 544.5 \\
 & \kw{LLM-CER}          & 0.599 & 0.753 & 0.338 & 794.5 \\
 & \textbf{{\sf CohesER}} & \textbf{0.817} & \textbf{0.902} & \textbf{0.021} & \textbf{32.5} \\
\addlinespace[1.5pt]
\multirow{3}{*}{\emph{Citeseer}}
 & \kw{ComEM}            & 0.517 & 0.685 & 31.781 & \textbf{1248.9} \\
 & \kw{LLM-CER}          & \textbf{0.924} & \textbf{0.961} & 1.595 & 6395.3 \\
 & \textbf{{\sf CohesER}} & 0.866 & 0.929 & \textbf{0.703} & 2143.4 \\
\addlinespace[1.5pt]
\multirow{3}{*}{\emph{DBLP-Google}}
 & \kw{ComEM}            & 0.551 & 0.731 & 26.067 & \textbf{1576.7} \\
 & \kw{LLM-CER}          & 0.701 & 0.833 & 1.966 & 7158.0 \\
 & \textbf{{\sf CohesER}} & \textbf{0.770} & \textbf{0.870} & \textbf{0.397} & 2590.8 \\
\addlinespace[1.5pt]
\multirow{3}{*}{\emph{Sigmod-Alaska}}
 & \kw{ComEM}            & 0.574 & 0.735 & 2.742 & 277.2 \\
 & \kw{LLM-CER}          & \textbf{0.610} & 0.757 & 0.433 & 1306.2 \\
 & \textbf{{\sf CohesER}} & 0.609 & \textbf{0.759} & \textbf{0.042} & \textbf{81.5} \\
\addlinespace[1.5pt]
\multirow{3}{*}{\emph{AS}}
 & \kw{ComEM}            & 0.477 & 0.651 & 7.598 & 1309.2 \\
 & \kw{LLM-CER}          & 0.563 & \textbf{0.727} & 0.683 & 3373.1 \\
 & \textbf{{\sf CohesER}} & \textbf{0.572} & 0.698 & \textbf{0.061} & \textbf{302.3} \\
\addlinespace[1.5pt]
\multirow{3}{*}{\emph{Song}}
 & \kw{ComEM}            & 0.483 & 0.658 & 42.811 & 1775.3 \\
 & \kw{LLM-CER}          & 0.697 & 0.822 & 0.617 & 2675.7 \\
 & \textbf{{\sf CohesER}} & \textbf{0.781} & \textbf{0.878} & \textbf{0.281} & \textbf{499.3} \\
\addlinespace[1.5pt]
\multirow{3}{*}{\emph{Music}}
 & \kw{ComEM}            & 0.695 & 0.822 & 66.293 & 3870.3 \\
 & \kw{LLM-CER}          & \textbf{0.786} & \textbf{0.879} & 1.800 & 8488.6 \\
 & \textbf{{\sf CohesER}} & 0.758 & 0.862 & \textbf{1.151} & \textbf{2081.1} \\
\addlinespace[1.5pt]
\multirow{3}{*}{\emph{Amazon-Google}}
 & \kw{ComEM}            & \textbf{0.539} & \textbf{0.711} & 7.254 & 1188.5 \\
 & \kw{LLM-CER}          & 0.523 & 0.706 & 0.435 & 2007.0 \\
 & \textbf{{\sf CohesER}} & 0.400 & 0.603 & \textbf{0.097} & \textbf{419.1} \\
\addlinespace[1.5pt]
\multirow{3}{*}{\emph{Walmart-Amazon}}
 & \kw{ComEM}            & 0.599 & 0.750 & 6.119 & 1009.8 \\
 & \kw{LLM-CER}          & \textbf{0.680} & \textbf{0.812} & 0.334 & 1645.5 \\
 & \textbf{{\sf CohesER}} & 0.523 & 0.708 & \textbf{0.076} & \textbf{239.3} \\
\bottomrule
\end{tabular*}
\end{table}

\stitle{Exp~4.1: End-to-end comparison with leading methods.}
Combining Pre-Matching with {\sf QSS}, Table~\ref{tab:exp_main} compares {\sf CohesER} against \kw{ComEM} and \kw{LLM-CER} on all nine datasets.
{\sf CohesER} achieves the lowest API cost on every benchmark. Compared with \kw{LLM-CER}, it reduces fees by $1.6\times$--$16.1\times$ ($\$2.83$ vs.\ $\$8.20$ total) and runtime by $2.8\times$--$24.4\times$, including $16.1\times$ lower cost and $24.4\times$ speedup on \emph{Cora} ($794.5\,\text{s}\to 32.5\,\text{s}$), $10.3\times$--$11.2\times$ lower cost and $11.2\times$--$16.0\times$ speedup on \emph{Sigmod-Alaska} and \emph{AS}, and $4.1\times$ speedup on \emph{Music}. Against \kw{ComEM}, API spend drops by $45\times$--$211\times$ ($\$2.83$ vs.\ $\$195.11$), while \kw{ComEM} runs faster on \emph{Citeseer} and \emph{DBLP-Google} only via concurrent calls at $45\times$--$66\times$ the cost.
Overall, {\sf CohesER} attains the highest mean \textsc{Acc} across all nine datasets ($0.677$ vs.\ $0.676$ for \kw{LLM-CER} and $0.556$ for \kw{ComEM}) and matches \kw{LLM-CER} in mean FP ($0.801$ vs.\ $0.806$), lifting \textsc{Acc} on \emph{Cora} ($+21.8$ points), \emph{DBLP-Google} ($+6.9$), \emph{Song} ($+8.4$), and \emph{AS} ($+0.9$) and winning FP on \emph{Sigmod-Alaska}. Savings follow dispersion $E_d$ via Eq.~\eqref{eq:quotient-edges}: high-$E_d$ tables (\emph{Cora}, \emph{Sigmod-Alaska}, \emph{AS}) reach $0.671$--$0.979$ Coverage and $11\times$--$24\times$ speedups, whereas on catalogs across two sources (\emph{Amazon-Google}, \emph{Walmart-Amazon}, $E_d\approx 2$) dense cliques can merge very similar sibling SKUs (Table~\ref{tab:exp_structure}), trading lower default accuracy for $4.4\times$--$4.5\times$ lower cost and $4.8\times$--$6.9\times$ speedup.

\begin{table}[t]
\caption{Ablation of {\sf QSS} against \kw{PairWise} and \kw{Random} batching at $\kappa{=}10$ (\#B: LLM calls; T: total selection time in ms; Sz: mean batch size).}
\label{tab:qss_ablation}
\centering
\scriptsize
\setlength{\tabcolsep}{2.2pt}
\begin{tabular*}{\columnwidth}{@{\extracolsep{\fill}}lrrrrrrr@{}}
\toprule
\multirow{2}{*}{\textbf{Dataset}} & \textbf{\textsf{PairWise}} & \multicolumn{3}{c}{\textbf{\textsf{Random}}} & \multicolumn{3}{c}{\textbf{{\sf QSS}}} \\
\cmidrule(lr){2-2}\cmidrule(lr){3-5}\cmidrule(lr){6-8}
 & \#B & \#B & T (ms) & Sz & \#B & T (ms) & Sz \\
\midrule
\emph{Cora}           & 771      &    68 &    0.4 & 4.59 & \textbf{65}      &    10.7 & 3.88 \\
\emph{Citeseer}       & 4{,}724  & 2{,}258 &  4.4 & 2.53 & 2{,}261          &    63.1 & 2.52 \\
\emph{DBLP-Google}    & 3{,}968  & 1{,}787 &  3.6 & 2.44 & 1{,}796          &    48.1 & 2.42 \\
\emph{Sigmod-Alaska}  & 2{,}333  &   201 &    2.3 & 4.74 & \textbf{158}     &    25.8 & 2.80 \\
\emph{AS}             & 61{,}951 & 2{,}422 & 400.3 & 9.69 & \textbf{262}    &   809.0 & 5.74 \\
\emph{Song}           & 2{,}179  &   995 &    2.0 & 2.53 & 997              &    28.1 & 2.53 \\
\emph{Music}          & 5{,}210  & 2{,}994 &  6.0 & 2.32 & \textbf{2{,}987} &    75.5 & 2.28 \\
\emph{Amazon-Google}  & 49{,}091 & 2{,}576 & 1{,}048.0 & 9.59 & \textbf{409} & 1{,}227.2 & 6.63 \\
\emph{Walmart-Amazon} & 13{,}915 & 1{,}024 & 179.4 & 8.58 & \textbf{347}    &   332.7 & 5.43 \\
\bottomrule
\end{tabular*}
\end{table}

\begin{table*}[t]
\caption{End-to-end performance of {\sf CohesER} across three LLM backbones on nine benchmarks (bottom row: total Cost and mean \textsc{Acc}, FP, and Time across all nine datasets).}
\label{tab:model_compare}
\centering
\scriptsize
\begin{tabular*}{\textwidth}{@{\extracolsep{\fill}}lcccccccccccc@{}}
\toprule
\multirow{2}{*}{\textbf{Dataset}} & \multicolumn{4}{c}{\textbf{\textsf{GPT-5.4-mini}}} & \multicolumn{4}{c}{\textbf{\textsf{GPT-5.4}}} & \multicolumn{4}{c}{\textbf{\textsf{GPT-5.5}}} \\
\cmidrule(lr){2-5}\cmidrule(lr){6-9}\cmidrule(lr){10-13}
 & Cost (\$) & \textsc{Acc} & FP & Time (s) & Cost (\$) & \textsc{Acc} & FP & Time (s) & Cost (\$) & \textsc{Acc} & FP & Time (s) \\
\midrule
\emph{Cora}           & 0.021 & 0.817 & 0.902 &   32.5 & 0.069 & 0.841 & 0.912 &   32.0 & 0.140 & 0.824 & 0.905 &   32.3 \\
\emph{Citeseer}       & 0.703 & 0.866 & 0.929 & 2143.4 & 2.343 & 0.861 & 0.927 & 2178.6 & 4.687 & 0.867 & 0.929 & 2162.3 \\
\emph{DBLP-Google}    & 0.397 & 0.770 & 0.870 & 2590.8 & 1.323 & 0.775 & 0.872 & 2589.4 & 2.645 & 0.776 & 0.874 & 2598.4 \\
\emph{Sigmod-Alaska}  & 0.042 & 0.609 & 0.759 &   81.5 & 0.140 & 0.624 & 0.771 &   91.5 & 0.280 & 0.639 & 0.782 &   94.7 \\
\emph{AS}             & 0.061 & 0.572 & 0.698 &  302.3 & 0.198 & 0.556 & 0.695 &  294.0 & 0.408 & 0.571 & 0.704 &  303.5 \\
\emph{Song}           & 0.281 & 0.781 & 0.878 &  499.3 & 0.937 & 0.767 & 0.869 &  502.8 & 1.873 & 0.759 & 0.863 &  513.3 \\
\emph{Music}          & 1.151 & 0.758 & 0.862 & 2081.1 & 3.832 & 0.757 & 0.861 & 2078.3 & 7.678 & 0.758 & 0.862 & 2082.4 \\
\emph{Amazon-Google}  & 0.097 & 0.400 & 0.603 &  419.1 & 0.352 & 0.424 & 0.610 &  456.1 & 0.761 & 0.438 & 0.623 &  493.0 \\
\emph{Walmart-Amazon} & 0.076 & 0.523 & 0.708 &  239.3 & 0.285 & 0.567 & 0.731 &  269.5 & 0.564 & 0.561 & 0.730 &  266.3 \\
\midrule
\textbf{Total \$ / Mean} & \textbf{2.83} & 0.677 & 0.801 & \textbf{932.1} & 9.48 & 0.686 & 0.805 & 943.6 & 19.04 & \textbf{0.688} & \textbf{0.808} & 949.6 \\
\bottomrule
\end{tabular*}
\end{table*}

\stitle{Exp~4.2: {\sf QSS} batch selection ablation.}
To test {\sf QSS} on the compressed quotient graph $G'_i$, Table~\ref{tab:qss_ablation} compares {\sf QSS} against \kw{PairWise} querying and \kw{Random} connected batching at $\kappa=10$.
{\sf QSS} cuts LLM calls by $11.5\times$ in geometric mean over \kw{PairWise} (from $1.7\times$ on \emph{Music}, $5{,}210\to 2{,}987$, to $236\times$ on \emph{AS}, $61{,}951\to 262$). It also beats \kw{Random} on six of nine benchmarks, including $9.2\times$ on \emph{AS} ($262$ vs.\ $2{,}422$), $6.3\times$ on \emph{Amazon-Google} ($409$ vs.\ $2{,}576$), and $3.0\times$ on \emph{Walmart-Amazon} ($347$ vs.\ $1{,}024$). \kw{Random} yields larger batches ($\text{Sz}\approx 9.6$ vs.\ $5.7$--$6.6$) only because it fills queries with weakly linked boundary nodes that fail to merge, while {\sf QSS} resolves dense neighborhoods first. When remaining components already have size $\le\kappa$, both methods take one component per call and tie within $0.5\%$ ($\text{Sz}\approx 2.3$--$2.5$). Total {\sf QSS} selection takes $<100$\,ms on six datasets and peaks at $1.23$\,s across $409$ batches on \emph{Amazon-Google} ($3.0$\,ms per call), adding negligible overhead while saving prompt tokens and network round trips.

\stitle{Exp~4.3: Robustness across LLM backbones.}
Table~\ref{tab:model_compare} tests {\sf CohesER} across \kw{GPT-5.4-mini}, \kw{GPT-5.4}, and \kw{GPT-5.5}. On each dataset, \textsc{Acc} changes by at most $0.044$ ($0.677\to 0.688$ mean) and FP by at most $0.023$ ($0.801\to 0.808$ mean), since Pre-Matching resolves dense entity cores before calling the LLM. On \emph{Citeseer} and \emph{Music}, \textsc{Acc} shifts by $\le 0.006$ across models while fees rise $6.7\times$, and larger models mainly aid ambiguous catalogs (\emph{Amazon-Google}: $0.400\to 0.438$, \emph{Walmart-Amazon}: $0.523\to 0.567$). Total cost scales $6.7\times$ ($\$2.83\to\$19.04$) while mean runtime stays within $1.9\%$ ($932.1\to 949.6$\,s).

\subsection{Scalability}
\label{sec:exp_scalability}

\begin{figure}[t]
\centering
\includegraphics[width=0.96\columnwidth]{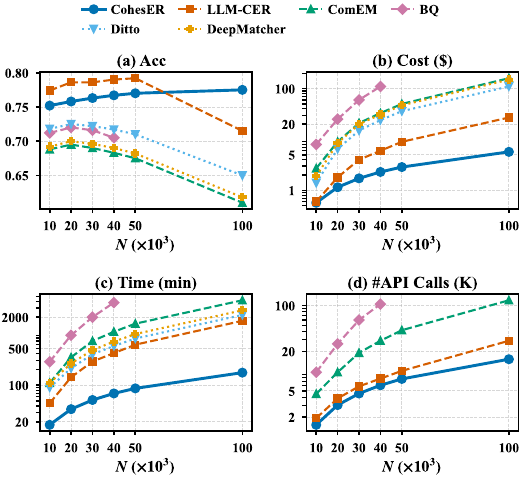}
\caption{End-to-end scalability on Music10K--Music100K: (a)~\textsc{Acc}, (b)~Cost, (c)~Time, and (d)~\#API Calls.}
\label{fig:scalability_N}
\end{figure}

\begin{figure}[t]
\centering
\includegraphics[width=0.96\columnwidth]{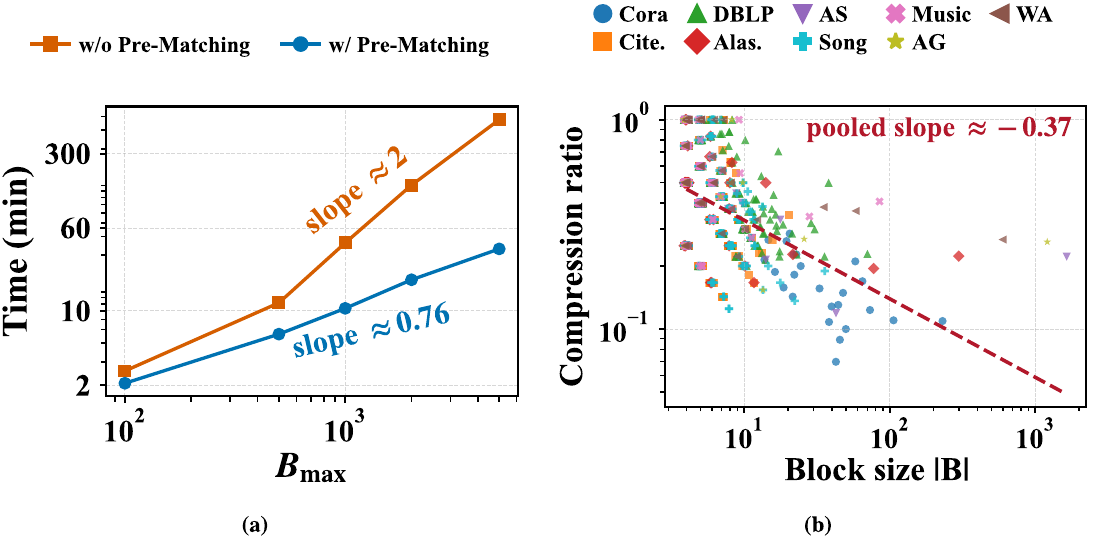}
\caption{Scaling with block size: (a)~runtime vs.\ $B_{\max}$ on \emph{Music} with fitted exponents $p$ in $\mathrm{Time}\propto B_{\max}^{p}$; (b)~compression ratio $|B'_i|/|B_i|$ vs.\ block size $|B|=|B_i|$ across all nine datasets.}
\label{fig:scalability_bmax}
\end{figure}

\stitle{Exp~5.1: Scaling with dataset size $N$.}
Holding duplicate count per entity fixed across corpus subsets from 10K to 100K records (Figure~\ref{fig:scalability_N}), {\sf CohesER} keeps steady \textsc{Acc} near $0.75$--$0.78$ across the $10\times$ jump (Figure~\ref{fig:scalability_N}(a)) and overtakes \kw{LLM-CER} and supervised PLMs at 100K as collisions across entities hurt uncontracted matchers. In Figures~\ref{fig:scalability_N}(b)--(d), its API Cost, Time, and call count grow nearly linearly with $N$ and stay lowest among LLM methods at every scale (well below PLM GPU training and inference costs in (b)), whereas \kw{BQ} exceeds 72\,h past 40K records.

\stitle{Exp~5.2: Scaling with maximum block size $B_{\max}$.}
Holding $N$ fixed on \emph{Music}, we vary $B_{\max}\in\{100,500,1000,2000,5000\}$ and fit $\mathrm{Time}\propto B_{\max}^{p}$ (Figure~\ref{fig:scalability_bmax}(a)). Without Pre-Matching, runtime grows quadratically ($p\approx 2.0$, about $4\times$ slower per doubling of $B_{\max}$). With Pre-Matching, growth becomes sublinear ($p=0.76$, about $1.7\times$ per doubling). Figure~\ref{fig:scalability_bmax}(b) confirms Eq.~\eqref{eq:quotient-edges}: across all nine datasets, the compression ratio $|B'_i|/|B_i|$ decreases with $|B_i|$ at a pooled log-log slope of $-0.37$, as larger blocks hold larger duplicate groups $\bar{s}_i$ and higher Coverage $c_i$.

\section{Conclusion}
\label{sec:conclusions}

We presented {\sf CohesER}, an entity resolution framework that lowers matching time and API cost through progressive block-graph contraction. Modeling entities in each block as High-Confidence Cohesive Structures (HCCs), we proved exact HCC decomposition NP-complete and introduced the $\alpha$-Core-Clique ({\sf ACC}) with a fast HCC boundary check. Top-Down Decomposition contracts strict {\sf ACC} cliques above an adaptive MAD block floor into dual vector and medoid super-records, while our Question Selection Strategy ({\sf QSS}) greedily grows connected LLM batches on the quotient graph. Across nine benchmarks under shared defaults, {\sf ACC} best balances purity and Coverage among six subgraph models, Pre-Matching accelerates four PLM and LLM matchers by $4.9\times$--$6.6\times$, and {\sf QSS} reduces LLM calls by $11.5\times$ in geometric mean over pairwise prompting. End to end, {\sf CohesER} achieves the highest mean \textsc{Acc} at the lowest API cost on every dataset, cutting fees by $1.6\times$--$16.1\times$ and runtime by $2.8\times$--$24.4\times$ over leading clustering methods while reducing block scaling from quadratic ($p\approx 2.0$) to sublinear ($p=0.76$). Future work will explore sparse catalogs, streaming updates, and multimodal ER.

\bibliographystyle{ACM-Reference-Format}
\bibliography{ref}

\end{document}